\documentclass[a4paper,fleqn]{cas-sc}
\usepackage{amsmath} %
\usepackage{iftex}
\ifpdftex\else
\usepackage[no-math]{fontspec}
\IfFontExistsTF{Charis SIL}
  {\setmainfont{Charis SIL}[Ligatures=TeX]}
  {\setmainfont{lmroman10-regular.otf}[
    BoldFont=lmroman10-bold.otf,
    ItalicFont=lmroman10-italic.otf,
    BoldItalicFont=lmroman10-bolditalic.otf,
    SmallCapsFont=lmromancaps10-regular.otf,
    Ligatures=TeX]}
\fi

\usepackage{xcolor}
\usepackage[normalem]{ulem}
\usepackage[numbers,sort&compress]{natbib}
\usepackage[nameinlink,capitalise]{cleveref}
\usepackage{tabularx}

\usepackage{longtable}
\usepackage{enumitem}
\usepackage{caption}
\usepackage{subcaption}
\newlength{\panelh}\newlength{\panelhb} %
\usepackage{algorithm}
\usepackage{algpseudocode}
\usepackage{float}
\usepackage{tikz}
\usepackage{soul}
\usetikzlibrary{shapes.geometric, arrows.meta, positioning, calc}

\definecolor{flowblue}{HTML}{2A78D6}
\definecolor{flowgreen}{HTML}{0E8A5F}
\definecolor{floworange}{HTML}{C05B21}
\definecolor{flowred}{HTML}{C43D3C}
\definecolor{flowink}{HTML}{3A3A38}

\definecolor{fluored}{HTML}{FF5C8A}
\definecolor{fluogreen}{HTML}{39FF14}
\definecolor{fluoblue}{HTML}{00DFFF}

\makeatletter
\@ifundefined{bluerev}{}{}
\@ifundefined{bluerevst}{\DeclareRobustCommand{\bluerevst}[1]{\ifmmode\text{\textcolor{blue}{\sout{$#1$}}}\else\textcolor{blue}{\sout{#1}}\fi}}{}
\@ifundefined{blueRev}{}{}
\@ifundefined{blueRevST}{}{}
\makeatother

\newcommand{\agentname}{Geo2FEA\xspace}
\newcommand{\meshready}{\texttt{mesh\_ready}}
\newcommand{\preprocessingready}{\texttt{preprocessing\_ready}}
\newcommand{\blocked}{\texttt{blocked\_with\_audited\_reason}}
\newcommand{\failed}{\texttt{failed\_with\_reproducible\_evidence}}
\newcommand{\HD}{\mathrm{HD}}
\newcommand{\MSD}{\mathrm{MSD}}
\newcommand{\PSNR}{\mathrm{PSNR}}

\makeatletter
\AtEndDocument{\clearpage
\immediate\write\@auxout{\string\csxdef{lastpage}{\the\numexpr\value{page}-1\relax}}}
\makeatother

\begin{document}
\let\WriteBookmarks\relax
\def\floatpagepagefraction{1}
\def\textpagefraction{.001}

\shorttitle{Agentic system for auditable geometry repair, defeaturing, and mesh generation}
\shortauthors{N.~Useche Castillo et~al.}

\title[mode = title]{Agentic System for Auditable Geometry Repair, Defeaturing, and Mesh Generation for Finite Element Analysis}

\author[1,2]{Nicolas Useche Castillo}
\author[1]{Mahmoud Golestanian}
\author[1]{Hector Gomez}

\affiliation[1]{organization={School of Mechanical Engineering, Purdue University},
country={USA}}
\affiliation[2]{organization={Departamento de Ingenier\'ia Mec\'anica, Universidad de los Andes},
country={Colombia}}

\begin{abstract}
Geometric models created in computer-aided design (CAD) programs or reconstructed from scans often have to be repaired or simplified before they can be reused for other purposes, such as editing in CAD, rendering or printing in computer graphics, or meshing for finite element analysis (FEA). In current workflows, this preprocessing is often manual and time-consuming, and automating it requires understanding the geometry and choosing each operation according to the intended use of the model. In this work, we present \agentname, an agentic framework, driven by a single general-purpose language model, that repairs, defeatures, and meshes CAD models, polygon meshes, and multi-file assemblies according to a natural-language request. \agentname combines the following distinctive characteristics: (1) No case-specific thresholds, coordinates, or face identifiers are hard-coded in the framework, (2) No geometry operation is accepted without passing deterministic validation gates, and (3) No run is delivered without a record of what was removed, preserved, and repaired. In the repair of faulty surfaces, the framework delivers watertight, edge-manifold surfaces that preserve the input object for 35 of 41 models from a published repair study. It also repairs and meshes 84 of 100 models from the Thingi10K dataset that Gmsh cannot mesh without repair, and the resulting tetrahedral meshes contain no inverted elements. In targeted defeaturing and assembly, it removes the features specified in the request, namely, engraved letters from a CAD model and implant hardware from a scanned spine, and builds one cerebrospinal-fluid domain from three anatomical surfaces that touch and overlap. The meshes requested in these cases contain no inverted elements, and every element satisfies the quality requirement stated in the request. In short, \agentname is an automated and auditable preprocessing framework that delivers, with every run, the record needed to review and reproduce it.
\end{abstract}


\maketitle

\section{Introduction}
\label{sec:introduction}

A geometric model, whether created in a computer-aided design (CAD) program or not, usually has to be prepared before it is put to its next use. For example, its defects are repaired, its irrelevant details are removed, and, if the model is to be analyzed via finite elements, a mesh is generated from it~\cite{attene2013repair,thakur2009cadSimplification}. These three operations are known as repair, defeaturing, and meshing, respectively. In current workflows, they require significant human intervention.

The defects a model carries depend on its source, and the preparation it needs depends on its destination. A boundary representation of an object may arrive with gaps, missing seams, and inconsistent orientations~\cite{opencascadeShapeHealing,marussig2018trimming}. A mesh reconstructed from a scan may come with holes, disconnected fragments, self-intersections, and non-manifold edges~\cite{attene2013repair,botsch2010pmp}. For example, in the Thingi10K collection of $10{,}000$ 3D-printing models, $45\%$ of the models self-intersect and $29\%$ have more than one connected component~\cite{zhou2016thingi10k}. The ultimate intended use of the geometric model sets which of these defects have to be corrected and which details have to be removed. A CAD model may need to be healed before it can be edited~\cite{opencascadeShapeHealing} and defeatured before it is reused in a new design~\cite{thakur2009cadSimplification}. A polygon mesh may require repair before Boolean operations, depending on the input requirements of the algorithm
used~\cite{zhou2016arrangements}. Finally, a mesh used in computer graphics has to keep its original appearance after repair~\cite{zheng2024visualPreserving}.

Finite element analysis (FEA)~\cite{hughes2000fem} imposes stricter requirements than any of the applications above. A volume mesh can only be generated inside a watertight and manifold boundary, the contacts between the parts of an assembly have to be resolved, and every preserved detail has to be meshed. Thus, a fillet or a hole that is orders of magnitude smaller than the part sets the local element size, inflates the element count, and degrades the element quality in the transition to the coarser mesh around it~\cite{cheng2012delaunay}. Simulation engineers receive CAD models that were built for manufacturing, visualization, or marketing rather than for analysis. Such models combine the defects listed above with engraved text, logos, fasteners, and other details that matter for the product but not for the simulation. Translating CAD files into a mesh is estimated to take more than $80\%$ of the design-through-analysis time for complex engineering models~\cite{cottrell2009iga}.

The right preprocessing operation depends on the geometry and on the analysis the model is intended for. A detail that is irrelevant for one analysis may change the response in another, and a repair that closes the surface may also close an opening that was meant to stay open. A geometric check can confirm that an operation did what it was asked to do, but not that it was the right operation for the analysis. Therefore, an automated preprocessing system has to record why each operation was chosen as well as how its result was checked. This record is the evidence that verification and validation require~\cite{oberkampf2010vv}.

Automated preprocessing has been mostly studied one operation at a time, namely, (a) mesh repair, primarily in computer graphics, (b) defeaturing, primarily in CAD, and (c) mesh generation for FEA:
\begin{itemize}
\item [(a)] Mesh repair methods remove holes, disconnected fragments, self-intersections, degenerate elements, and non-manifold vertices and edges from faceted inputs. The basic operations from which repair methods are built are discussed in~\cite{botsch2010pmp}. The most common strategies are described in~\cite{attene2013repair}, which divides them into local and global methods. Local methods correct each defect where it occurs and leave the rest of the surface untouched. MeshFix converts defective polygonal input into a manifold and watertight triangle mesh without global resampling~\cite{attene2010meshfix}. There are software libraries that implement local repairs. The Computational Geometry Algorithms Library (CGAL) removes duplicate points and polygons and handles non-manifold vertices for polygon meshes~\cite{cgalPMP}. The Open CASCADE Shape Healing module implements similar operations for boundary representations~\cite{opencascadeShapeHealing}. Local methods preserve the input, but they do not guarantee a valid output when the defects are severe. Global methods rebuild the whole surface from a classification of space into inside and outside. Volumetric methods resample an implicit reconstruction of the interior~\cite{ju2004repair}. Generalized winding numbers make the classification robust to gaps and self-intersections~\cite{jacobson2013winding}. Convex-polyhedral meshing yields solids directly from defective surfaces~\cite{diazzi2021polyhedral}, and alpha wrapping produces a watertight envelope that strictly encloses the input~\cite{portaneri2022alphawrap}. Global methods return a closed surface for almost any input, but they replace the input surface, so details can be lost and openings closed. More recent methods constrain what the repair may change, namely, the appearance of the model as seen from a set of views~\cite{zheng2024visualPreserving}, the floating-point coordinates of the surface when self-intersections are resolved~\cite{valque2025selfintersect}, and the geometric features of the model~\cite{wen2025featurePreserving}. However, all of these methods judge a repair by the geometry alone. None of them knows which openings or details the intended analysis requires.

\item [(b)] Defeaturing methods remove the details that increase the meshing effort and the computational cost while having a small effect on the results of the intended simulation. The techniques used for removal are classified in~\cite{thakur2009cadSimplification} into four groups: techniques that act on surface entities, on volume entities, or on explicit features, and techniques that reduce the dimension of the model. A separate question is which features should be removed. Convolutional neural networks have been trained to recognize features that are candidates for removal~\cite{zhang2018featurenet}. Ref.~\cite{danglade2014ml} trained classifiers using past decisions of experts to decide if a feature should be removed based on its size and its distance to the boundary. Other studies quantify the effect of a removal on the solution. The error that a removed feature introduces into the simulation is bounded a posteriori in~\cite{turevsky2008defeaturing}. The defeaturing error is analyzed and estimated a posteriori in~\cite{buffa2022defeaturing}, and the analysis is extended to complex geometries with Neumann features in~\cite{antolin2024defeaturing}. These methods either learn removal rules for a given simulation intent or bound the error of a removal that has already been chosen, so fully automated defeaturing remains an open problem.

\item [(c)] Automatic mesh generation is provided by tools such as Netgen, which uses advancing-front strategies for surface and volume meshing~\cite{schoberl1997netgen}, Gmsh, which combines CAD, meshing, and post-processing in one finite element mesh generator~\cite{geuzaine2009gmsh}, and TetGen, which implements Delaunay-based tetrahedralization~\cite{si2015tetgen,cheng2012delaunay}. These tools require a valid input domain, since a non-watertight, self-intersecting, or non-manifold surface or an unresolved contact either causes the mesher to fail or produces a mesh that is not valid for the simulation. A different line of work meshes defective input directly. TetWild and its fast variant convert triangle soups with self-intersections and gaps into valid tetrahedral meshes without a separate repair stage~\cite{hu2018tetwild,hu2020ftetwild}. However, these methods deliver a mesh rather than a repaired surface, and they do not record which parts of the input were altered or removed.
\end{itemize}
Beyond these three operations, large language model (LLM) agents can coordinate tool-based workflows. Standard building blocks of agentic systems are the ReAct loop that interleaves tool calls with reasoning traces~\cite{yao2023react}, the revision of a plan from feedback on a previous failure~\cite{shinn2023reflexion,madaan2023selfrefine}, conversation frameworks in which several agents decompose tasks, call external tools, and exchange intermediate results~\cite{wu2023autogen}, and the assignment of specialized roles to cooperating agents~\cite{hong2024metagpt}. %
Graph-based execution tools support control flow that loops through validation, repair, and re-execution instead of following a fixed linear chain~\cite{langgraphDocs}. Such a loop matters for geometry preprocessing because a failure is discovered only after the repair or meshing operation has been attempted. In engineering, the use of LLMs across design and manufacturing was surveyed in~\cite{makatura2023llm}. LLMs were then used to generate parametric CAD models from text~\cite{khan2024text2cad} and to connect mechanics and materials knowledge across scales~\cite{buehler2024mechgpt}. In computational fluid dynamics (CFD), MetaOpenFOAM sets up OpenFOAM cases from natural language~\cite{chen2024metaopenfoam}, and OpenFOAMGPT adds retrieval augmentation to the same task~\cite{pandey2025openfoamgpt}. MechAgents applies a team of agents to write, execute, and self-correct finite element code for classical elasticity problems under different boundary conditions, domain geometries, meshes, and constitutive laws~\cite{ni2024mechagents}, and VFEAgent automates finite element modeling from images and problem descriptions through a verification-first code-synthesis pipeline~\cite{zhang2026vfeagent}. However, less emphasis has been placed on agents that address geometry preprocessing. 

In this work, we present \agentname, an LLM-agent framework for the auditable preprocessing of STEP boundary representations, STL and OBJ polygon meshes, and multi-file assemblies into repaired surfaces and tetrahedral meshes. Given a natural-language request, \agentname first turns the request into a run specification and plans the geometry operations for the input at hand. It then writes and reviews the script that carries out these operations. Lastly, it validates the resulting geometry and mesh against deterministic gates and reports the outcome in machine-readable and human-readable form. Although the target of this work is FEA, the inputs, the operations, and the topology and visual-similarity metrics of \agentname are those of CAD and polygon-mesh processing. Thus, the defeatured models and watertight surfaces it delivers are not limited to FEA use. \agentname combines the following distinctive characteristics:
(1) no case-specific thresholds, coordinates, or face identifiers are hard-coded in the framework, whose permanent code only orchestrates, reviews, and validates, since every geometry modification is carried out by a script generated for the current input,
(2) no geometry operation is accepted on the basis of an agent summary, since every operation has to pass deterministic validation gates, and
(3) no run is delivered without a record of what was removed, preserved, and repaired, whether the run is accepted, blocked, or failed.

Since a repaired geometry can be watertight while discarding too much of the input, fragmenting the object, or erasing a protected feature, we evaluate each run by both the geometry it produces and the record that supports it. A quantitative evaluation of targeted defeaturing in terms of feature-removal precision, false-deletion counts, and preserved-feature counts is left to future work.

The paper is outlined as follows. \Cref{sec:framework} presents the framework and its architecture. \cref{sec:metrics} explains the test cases and the metrics that decide whether a run is accepted. The results are divided into three sections. \Cref{sec:results_faulty_cad} tests the repair of topological defects while the shape and the appearance of the object are preserved. \Cref{sec:case_studies} tests targeted defeaturing, in which the framework has to recognize and remove the features described in the natural-language request and remove only those. \Cref{sec:assembly} tests the correction of assemblies, in which the framework has to understand the components and how they fit together before it can join them into one simulation domain. Here, the framework also has to generate a mesh of a pre-specified quality. \Cref{sec:conclusion} draws conclusions and discusses limitations and future work.
\section{The \agentname Framework}
\label{sec:framework}

\begin{figure}[pos=htbp]
\centering
\includegraphics[width=\linewidth]{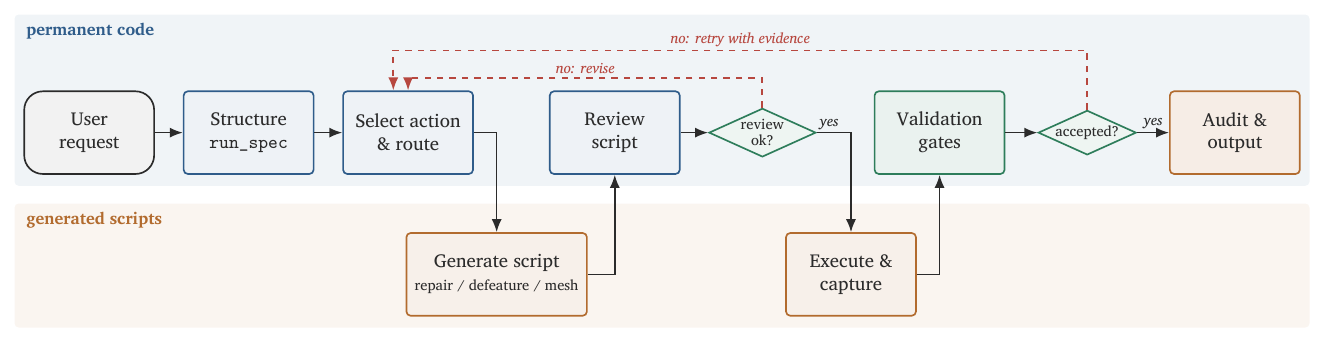}
\caption{(Color online) Closed-loop control flow of \agentname. The upper lane holds the permanent code, which structures the request, selects and routes the action, reviews the generated script, and validates the artifacts. The lower lane holds the run-specific scripts that repair, defeature, or mesh the geometry and capture the evidence. A script is executed only after it passes review, and a run is delivered only after its artifacts pass the validation gates. Solid arrows are the forward path, and the red dashed arrows return the run to action selection with the evidence of the failed attempt.}
\label{fig:framework_graph}
\end{figure}

\agentname takes a geometry and a preprocessing request and selects the operations needed to satisfy that request. Each operation is reviewed before execution and checked afterward. If the result is unsuitable, the controller uses the failed attempt to revise its next action, defining a self-improvement loop. \cref{fig:framework_graph} shows more details about \agentname's flow control.

\subsection{Problem Statement}
\label{sec:problem_statement}

Given an input geometry $G_0$, which may consist of one or more files, and a natural-language preprocessing request $q$, an  output directory $D$, and a maximum number of iterations $K$ in the agent's execution loop, the objective is to produce the final artifact package
\begin{equation}
\mathcal{A} = \{G_f, M_f, \mathcal{E}, \mathcal{R}\},
\end{equation}
where $G_f$ is the repaired or defeatured geometry, $M_f$ is the tetrahedral mesh produced when the request asks for a volume mesh, $\mathcal{E}$ is the evidence package, and $\mathcal{R}$ is the report package. The evidence package contains the topology audits, the mesh-quality metrics, the logs, the generated scripts, the before-and-after comparisons, the removed-component artifacts, and the validation summaries. The report package contains three records: (1) the run report lists the stages executed, the action selected at each iteration, and the terminal status, in machine-readable and human-readable form; (2) the run manifest records the input paths, the maximum number of iterations, and the LLM used; and (3) the artifact manifest indexes every file of the package with its hash, its producing stage, and its role. Thus, the evidence package holds what was measured and the report package what was decided. A reviewer can audit or reproduce the run from the two without rerunning the agents.

\subsection{Architecture}
\label{sec:architecture}

\agentname is implemented in Python, with LangGraph as the interface between the language model and the framework. The system is organized as an orchestration graph. The nodes of the graph coordinate the roles of the workflow, and the path through the graph depends on the user request, the input geometry, and the validation evidence collected during the run. All the agents are driven by the same model, gpt-5.5. The workflow covers six functional responsibilities: orchestration, faulty-geometry repair, defeaturing, meshing, validation, and auditing.

The central design principle is that no case-specific geometry operation is embedded in the permanent code of the framework. Instead, the permanent code only orchestrates, reviews, and validates, while every geometry operation is carried out by a Python script generated for the current input. The framework provides the geometry libraries that such a script may call. In this work, these are Open CASCADE~\cite{opencascadeShapeHealing} and FreeCAD~\cite{freecad} for boundary representations, PyMeshFix~\cite{attene2010meshfix}, PyMeshLab~\cite{pymeshlab}, and MeshLib for polygon meshes, and Gmsh~\cite{geuzaine2009gmsh} and TetGen~\cite{si2015tetgen} for mesh generation. Having a library available does not mean that a script may use it. Before a script is written, the script instruction names the library that this script is allowed to call, and the script reviewer rejects a script that calls any other.

These responsibilities are carried out by shared, role-specific agents and deterministic components. They share a structured run state, but each role has its own contract, tools, and responsibilities. The specialization of an agent comes from its contract. For geometry-modifying stages, we separate planning, script generation, script review, execution, and result interpretation, which prevents the system from applying an unreviewed change to the input geometry. The orchestration policy permits agents to create specialized subagents when a task requires further decomposition. Script review, execution, and numerical validation are deterministic. The six functional responsibilities are:

\begin{description}
\item[\textbf{Orchestration}.] The orchestrator receives the natural-language request, turns it into the structured task that every later agent must satisfy, and routes the case through the graph by deciding which of the repair, defeaturing, meshing, and validation stages the geometry needs and in which order.

\item[\textbf{Faulty-geometry repair}.] The framework inspects the input geometry and identifies the defects that prevent meshing, namely, boundary edges, non-manifold edges, disconnected fragments, self-intersections, duplicate entities, open shells, and invalid surface loops. If the defect is local and well defined, the main agent produces a targeted repair script. If the defect is complex, the task may be decomposed into smaller operations assigned to specialized subagents.

\item[\textbf{Defeaturing}.] The framework removes the features that are irrelevant to the intended FEA, such as engraved text, cosmetic details, logos, small hardware artifacts, and isolated non-physical components. It combines the user prompt with the topology and geometry information of the input to decide what is removed and what is preserved, as detailed in \cref{sec:feature_selection}.

\item[\textbf{Meshing}.] The framework prepares the repaired or defeatured geometry for surface or volume meshing. It selects the meshing parameters according to the target problem, the geometry scale, and the required output format, and it assigns or preserves the metadata needed by the downstream solver.

\item[\textbf{Validation}.] Each geometry-modifying stage is evaluated with the deterministic checks explained in \cref{sec:metrics} rather than with LLM judgment alone.

\item[\textbf{Auditing}.] The evidence package $\mathcal{E}$ is reviewed at the end of the run. If a \meshready{} claim, which is the acceptance mode defined in \cref{sec:execution_loop}, is not supported by the required validation artifacts, the run is downgraded to a weaker status.
\end{description}

The graph is closed-loop. After each repair, defeaturing, or meshing attempt, the validation results can return the case to a previous stage with explicit feedback. For example, a repaired surface that still contains non-manifold edges is routed back to the faulty-geometry repair stage. A mesh that contains inverted elements is routed back to the meshing stage. A defeaturing result that removes a preserved feature is routed back to the defeaturing stage with the preservation evidence.

\subsection{Execution Loop}
\label{sec:execution_loop}

The execution loop is stated in full in \Cref{alg:agentic_loop}. A run starts from the input geometry $G_0$, the user request $q$, the output directory $D$, and the maximum number of iterations $K$. The prompt evaluator first produces the prompt evaluation $P$, which records whether $q$ is specified well enough for geometry modification. If $q$ does not specify the task, the preservation requirements, the desired output, the acceptance criteria, or the failure policy in sufficient detail, the run stops before modifying the geometry and returns structured clarification questions to the user. Otherwise, $G_0$, $q$, $P$, and $K$ are combined into the run specification $S$, which defines what the system is allowed and expected to do and which every subsequent agent must satisfy. An iteration evaluates a plan of actions and is counted even if no script passes review.%

The evidence state is initialized as $\mathcal{E}_0 = \{S, P\}$. Before iteration $k$, the evidence state $\mathcal{E}_{k-1}$ contains the run specification, the geometry audit, the action history, the generated-script records, the script-review decisions, the execution logs, the validation reports, the artifact manifests, and the unresolved blockers. The manager agent selects the next operation from the current evidence state. We call $\mathcal{E}$ the evidence state of the final iteration. This means that the record left for review is the information the decisions were made from, not a summary written afterwards.

\paragraph{Structured decision contracts.}
Every agent output must satisfy an explicit schema before it can be used by another team. These schemas reduce the ambiguity between agents and make each decision machine-checkable before execution. \Cref{tab:execution_schemas} lists the structured records of a run, grouped by when they are written.

\begin{table}
\centering
\footnotesize
\setlength{\tabcolsep}{4pt}
\renewcommand{\arraystretch}{0.92}
\caption{Structured records of a run, grouped by when they are written. The records of the groups marked \emph{every run} are written whether the run is accepted, blocked, or failed. The per-iteration records exist for each iteration in which their stage runs.}
\label{tab:execution_schemas}
\begin{tabularx}{\linewidth}{@{}p{0.27\linewidth}X@{}}
\toprule
Record & Content and purpose \\
\midrule
\multicolumn{2}{@{}l}{\emph{Start of run, every run\vspace{2mm}}} \\
\texttt{prompt\_\allowbreak evaluation.json} & Task completeness, missing fields, preservation, output, acceptance, and failure-policy ambiguity, and clarification questions. Prevents geometry changes when the request is underspecified. \\
\texttt{run\_spec.json} & Input geometry, task type, target physics or downstream use, requested outputs, preservation rules, allowed artifact types, acceptance mode, and failure policy. This is the contract that all subsequent agents must satisfy. \\
\texttt{geometry\_\allowbreak audit.json} & Topology and component inspection of the input geometry, recorded before any change is attempted. \\
\midrule
\multicolumn{2}{@{}l}{\emph{Each iteration, when its stage runs\vspace{2mm}}} \\
\texttt{action\_\allowbreak decision.json} & Selected stage, rationale, required inputs, expected outputs, change scope, preconditions, validation plan, fallback action, and target team for rework. Makes the manager decision explicit before script generation. \\
\texttt{script\_\allowbreak instruction.json} & Script objective, allowed backend, allowed input and required output paths, required result file in JavaScript Object Notation (JSON), before-and-after metrics, and rollback artifacts. Constrains script generation and prevents unbounded geometry change. \\
\texttt{script\_\allowbreak review.json} & Approval status, safety issues, missing evidence or result files, unauthorized paths, direct text edits, and uncontrolled change risks. Determines whether a generated script is allowed to run. \\
\texttt{script\_\allowbreak result.json} & Command, return code, runtime, standard output and error paths, produced artifacts, result metrics, and input and output fingerprints. This is the reproducible execution evidence. \\
\texttt{validation\_\allowbreak summary.json} & Topology checks, watertightness, component counts, boundary and non-manifold edges, mesh quality, blockers, and rework instructions. Determines whether the current artifact satisfies the acceptance criteria. The final summary is kept for every run. \\
\midrule
\multicolumn{2}{@{}l}{\emph{Throughout the run, every run\vspace{2mm}}} \\
\texttt{llm\_\allowbreak conversation\_\allowbreak log.jsonl} & Agent-level interactions as JSON Lines records, namely, the run identifier, iteration, team, agent role, model, prompt or prompt hash, structured output, schema-validation result, tool calls, errors, and token usage when available. \\
\midrule
\multicolumn{2}{@{}l}{\emph{End of run, every run\vspace{2mm}}} \\
\texttt{pipeline\_\allowbreak report.json} & Stages executed, actions selected at each iteration, and terminal status, machine-readable. \\
\texttt{pipeline\_\allowbreak report.md} & The same record in human-readable form, written for review rather than for downstream parsing. \\
\texttt{run\_\allowbreak manifest.json} & Run-level configuration, namely, input paths, maximum number of iterations, model, and the terminal status that the evidence supports. \\
\texttt{artifacts\_\allowbreak manifest.json} & Artifact paths, roles, file hashes, producing stage, dependency links, and report status. Indexes every file needed to reproduce or audit the run. \\
\bottomrule
\end{tabularx}
\end{table}

At iteration $k$, the manager selects an action $a_k$ but does not modify the geometry. The script author must generate a run-specific Python script $c_k$, and the script reviewer must return an approval $R_k$ before $c_k$ is executed. A script is rejected if it writes outside the run directory, edits geometry files as raw text, omits a machine-readable result file, lacks rollback evidence, takes shortcuts without justification, or performs a modification broader than the approved scope. Execution then produces the execution record $X_k$ and validation produces the validation summary $Q_k$, so that the evidence state grows as $\mathcal{E}_k = \mathcal{E}_{k-1} \cup \{a_k, c_k, R_k, X_k, Q_k\}$.

\paragraph{Evidence-driven action selection.}
At each iteration, the manager selects $a_k$ from six action classes:
\begin{enumerate}[leftmargin=*]
\item \texttt{inspect}: Collect topology, component, or mesh-readiness information without modifying the geometry.
\item \texttt{repair}: Modify invalid topology, close boundaries, remove non-manifold contacts, or reconstruct defective local regions.
\item \texttt{defeature}: Remove the user-specified non-physical or simulation-irrelevant features while preserving the protected geometry.
\item \texttt{mesh}: Generate a surface or volume mesh.
\item \texttt{validate}: Evaluate topology, mesh quality, artifact completeness, and acceptance gates.
\item \texttt{report}: Write the final machine-readable and human-readable reports.
\end{enumerate}

The selected action depends on four quantities. First, the run specification defines the desired final state, such as a repaired surface, a defeatured CAD model, a tetrahedral mesh, or a combination of these states. Second, the validation evidence identifies which gates are currently failing. Third, the artifact history records which actions have already been attempted and whether they improved the metrics. Fourth, the maximum number of iterations $K$ limits how many additional attempts are allowed.

\paragraph{Closed-loop termination.}
The loop ends when one of the following four conditions is reached. 
\begin{enumerate}
	\item Successful completion: The current evidence satisfies the acceptance mode requested in \texttt{run\_spec.json}, which is either \meshready{} or \preprocessingready{}. A \meshready{} run requires that the mesh is (i) loadable, (ii) tetrahedral when a volume mesh is requested, (iii) free of inverted tetrahedra, and (iv) supported by validation reports and a passing artifact contract. The artifact contract is the final deterministic check that every required file exists, that the files are consistent with one another, and that the evidence supports the claimed terminal status. A \preprocessingready{} run accepts the cleaned geometry or surface package for downstream review even when a final tetrahedral mesh is not yet available.
	
	\item Audited blocker: This condition is reached when the system cannot proceed without additional user information, when the preservation requirements conflict with the repair requirements, when the geometry contains an unresolved interface or collision, or when validation determines that the produced artifact cannot satisfy the requested acceptance mode. In this case, the run ends as \blocked{}.
	
	\item Reproducible execution failure. If a backend fails, a generated script crashes, an environment dependency is missing, or the execution cannot produce the required result JSON, the framework records the command, the logs, the return code, and the artifacts available at the time of failure. A failure that can be recovered, such as a script error, is returned to the manager as evidence while the retry and iteration budgets permit. Otherwise, the failure is nonrecoverable, the run ends as \failed{}, and the failed attempt is retained.
	
	\item Budget exhaustion. The closed loop is bounded by a maximum number of iterations $K$ and, when the run environment specifies one, by a wall-clock budget. A run can also stop early if repeated iterations produce the same blocker without improving the metrics. As in the second condition, the run ends as \blocked{}, with the exhausted budget as the audited reason.
\end{enumerate}

\begin{algorithm}[htbp]
\footnotesize
\caption{Evidence-driven closed-loop preprocessing}
\label{alg:agentic_loop}
\begin{algorithmic}[1]
\Require Input geometry $G_0$, request $q$, output directory $D$, maximum number of iterations $K$
\State $P \gets \textsc{EvaluatePrompt}(q)$
\State write \texttt{prompt\_evaluation.json}
\If{$P$ has critical missing information}
\State write clarification report
\State \Return \texttt{blocked\_with\_audited\_reason}
\EndIf
\State $S \gets \textsc{BuildRunSpec}(G_0,q,P,K)$
\State $\mathcal{E}_0 \gets \{S,P\}$
\For{$k=1$ to $K$}
\If{\textsc{AcceptanceSatisfied}$(S,\mathcal{E}_{k-1})$}
\State \Return \textsc{AcceptedStatus}$(S,\mathcal{E}_{k-1})$
\EndIf
\State $a_k \gets \textsc{SelectAction}(S,\mathcal{E}_{k-1})$
\State $c_k \gets \textsc{AuthorScript}(a_k,S,\mathcal{E}_{k-1})$
\State $R_k \gets \textsc{ReviewScript}(c_k)$
\If{$R_k$ is rejected}
\State $\mathcal{E}_k \gets \mathcal{E}_{k-1}\cup\{a_k,c_k,R_k\}$
\State \textbf{continue}
\EndIf
\State $X_k \gets \textsc{ExecuteApprovedScript}(c_k,D)$
\State $Q_k \gets \textsc{ValidateArtifacts}(S,\mathcal{E}_{k-1},X_k)$
\State $\mathcal{E}_k \gets \mathcal{E}_{k-1}\cup\{a_k,c_k,R_k,X_k,Q_k\}$
\If{$X_k$ reports a nonrecoverable execution failure}
\State write final reports and failure evidence
\State \Return \texttt{failed\_with\_reproducible\_evidence}
\EndIf
\If{$Q_k$ reports unrecoverable blockers or no progress}
\State \Return \texttt{blocked\_with\_audited\_reason}
\EndIf
\EndFor
\If{\textsc{AcceptanceSatisfied}$(S,\mathcal{E}_K)$}
\State \Return \textsc{AcceptedStatus}$(S,\mathcal{E}_K)$
\EndIf
\State write final reports, manifests, and artifact-contract evidence
\State \Return \texttt{blocked\_with\_audited\_reason}
\end{algorithmic}
\end{algorithm}

\subsection{Geometry Change Policy}
\label{sec:change_policy}

Geometry change is denied by default. A change is accepted only when a saved run-specific script performs the operation, the exported artifacts record the removed or changed geometry, the before-and-after metrics are written, the rollback evidence is retained, and the validation gates pass. %
A script that fails review is never executed, and a change that is executed but fails a gate is kept in the run directory as evidence of the failed attempt, while the next attempt starts from the last accepted geometry.

\section{Test Cases, Validation Metrics, and Acceptance Criteria}
\label{sec:metrics}

\subsection{Test Cases}
\label{sec:test_cases}

The test cases are divided into three groups; see \cref{tab:test_cases}. The results of the three groups are presented in \cref{sec:results_faulty_cad,sec:case_studies,sec:assembly}, respectively. The groups differ in what the framework has to decide before it changes the geometry. In the repair tasks, the request asks for the same object with its defects removed. In the targeted-defeaturing tasks, the framework has to recognize which pieces of the geometry are the features that the request asks to remove, while everything else has to stay. In the assembly task, the framework has to understand how several separately segmented parts relate to one another before it can join them into one unified, meshable domain. In the targeted-defeaturing and assembly tasks, we also request a mesh with a predefined quality.

There are three repair sets. Because the goal of the repair is to fix the model only, we verify that the geometry is meshable by generating a mesh, but we do not impose requirements on the mesh quality. The first repair case (see \cref{tab:test_cases}) is a set of 41 faulty polygon models that were repaired in~\cite{zheng2024visualPreserving} with Visual-Preserving Mesh Repair (VPMR), a method that limits the change in the appearance of the model as seen from a set of views. This set is called the VPMR-reference set below. The VPMR study evaluates models from ShapeNet~\cite{chang2015shapenet} and Thingi10K~\cite{zhou2016thingi10k}. Here, the available repaired outputs serve as post-run comparisons. %
The 41 models were selected such that the set covers the defect types of interest, namely, edges shared by many faces, coincident or oppositely oriented sheets, fragmented contact assemblies, boundary-loop defects, and models whose surface can only be closed by changing the geometry. In the first repair set, each model is a single OBJ file. %
The second repair case is the raw-STL set, which consists of 100 STL files from Thingi10K. Each file is a faceted surface that may contain several shells. We use the original Thingi10K identifiers, which are listed in \cref{app:thingi_identifiers}. The models are taken in random order from the Thingi10K models with at least 50 faces and a file size of at most 50~MiB ($\approx$ 52.4 MB). Each raw STL file is first passed to Gmsh without any repair. Ten models that Gmsh could already mesh in this way were replaced, since they do not need the framework. The third repair case is the yolk sac of a chick embryo~\cite{srinivasan2026interstitial}, which is provided as two STL surfaces, namely, one representing the vasculature, and one representing the enclosing interstitial space. This case is of interest because the surfaces carry fine vessels and thin walls that have to be preserved during the repair, and because the two repaired solids are also meshed together as a conformal two-region assembly.

The targeted-defeaturing group contains two CAD models and one scan-derived surface. The CAD models are STEP files, namely, a game controller with 30 volumes and a control plate with two volumes. In the game controller, engraved letters have to be removed selectively, without changing the button cavities and the panel edges next to them. In the control plate, the engraved text has to be told apart from symbols of similar shape that have to stay. Importantly, the letters and symbols are not named in the STEP files, so the framework has to recognize them from the geometry. The scan-derived surface is an STL file of a human spine with an implant. In the spine, the hardware has to be removed while the bone must stay.

The assembly group contains an anatomical model whose parts are provided as separate STL files. The example consists of three files, which represent the spinal cord, the dura, and the nerve roots, and the task is to construct the fluid domain between them.

\begin{table}[pos=htbp]
\centering
\footnotesize
\setlength{\tabcolsep}{4pt}
\renewcommand{\arraystretch}{0.92}
\caption{Test cases of this work, grouped as in the results sections.}
\label{tab:test_cases}
\begin{tabularx}{\linewidth}{@{}>{\raggedright\arraybackslash}p{0.19\linewidth}>{\raggedright\arraybackslash}p{0.27\linewidth}Xl@{}}
\toprule
Case & Input & Request & Section \\
\midrule
\multicolumn{4}{@{}l}{\emph{Repair}\vspace{2mm}} \\
VPMR-reference set & 41 polygon models from VPMR assets & Repair the surface. The output is compared with the published VPMR repair & \cref{sec:vpmr_comparison} \\
Raw-STL set & 100 STL models from Thingi10K & Repair the surface & \cref{sec:faulty_meshready} \\
Chick embryo yolk sac & Segmented vasculature and surrounding mesoderm  & Preserve the vessels, repair the domains, and form a conformal two-region assembly  & \cref{sec:egg_yolk} \\
\midrule
\multicolumn{4}{@{}l}{\emph{Targeted defeaturing}\vspace{2mm}} \\
Game controller & CAD part with engraved labels & Remove the letters named in the request, by type and by location, and mesh & \cref{sec:snes_controller} \\
Control plate & CAD part with engraved text and symbols & Remove the text but keep the symbols, and mesh & \cref{sec:printer_plate} \\
Spine implant & Scanned human spine with implant hardware & Remove the implant, heal the bone surface, and mesh & \cref{sec:spine_implant} \\
\midrule
\multicolumn{4}{@{}l}{\emph{Assembly}\vspace{2mm}} \\
Spinal fluid domain & Spinal cord, dura, and nerve roots & Resolve the nerve--wall collisions and mesh the fluid domain & \cref{sec:assembly} \\
\bottomrule
\end{tabularx}
\end{table}

\subsection{Validation Metrics}
\label{sec:validation_metrics}

\subsubsection{Topology and Preservation Metrics}
\label{sec:topology_metrics}

\paragraph{Topology metrics.} %
We compute the topology metrics from surface connectivity. A triangulated surface $G$ is written as
\[
G = (V,E,F),
\]
where $V$ is the set of vertices, $E$ is the set of edges, and $F$ is the set of triangular faces. We define the edge incidence as
\[
\iota(e) = \#\{f \in F : e \subset f\}.
\]
An edge is a boundary edge if $\iota(e)=1$, a manifold interior edge if $\iota(e)=2$, and a non-manifold edge if $\iota(e)\geq 3$. For each geometry, we report the topology summary
\begin{equation}
T(G) =
\left(
N_v,\,
N_e,\,
N_f,\,
N_c,\,
N_b,\,
N_{nm},\,
I_{\max},\,
w,\,
m
\right),
\label{top-summ}
\end{equation}
where $N_v$, $N_e$, and $N_f$ are the numbers of vertices, edges, and faces, respectively, and $N_c$ is the number of connected components. Two faces belong to the same connected component when they are joined by a chain of faces that share edges, so $N_c=1$ for a single connected surface and $N_c=2$ for two disconnected pieces. The next three entries measure the defects of the surface, namely, the number of boundary edges $N_b = \#\{e \in E : \iota(e)=1\}$, the number of non-manifold edges $N_{nm} = \#\{e \in E : \iota(e)\geq 3\}$, and the maximum edge incidence $I_{\max}=\max_{e\in E}\iota(e)$. A surface is closed when $N_b=0$ and edge-manifold when $N_{nm}=0$, and both conditions are necessary for the closed volume boundaries required here. A surface that is closed and edge-manifold is called topology-clean. Vertex-manifoldness, orientation, self-intersections, and a valid interior require separate checks. The last two entries in Eq.~\eqref{top-summ} are flags. The flag $w$ states whether the surface is watertight, and the flag $m$ states whether it is meshable. The flag $m$ is not derived from the surface counts. It is set only after a mesh has been generated and has passed the mesh-readiness checks, namely, the four requirements of a \meshready{} run stated in \cref{sec:execution_loop}. %

Topology repair is evaluated by comparing the raw input geometry $G_0$ and the selected output $G_f$. We report the absolute changes
\begin{equation}
\Delta N_f = N_f(G_f)-N_f(G_0),
\qquad
\Delta N_c = N_c(G_f)-N_c(G_0),
\end{equation}
together with the defect reductions
\begin{equation}
\Delta N_b = N_b(G_0)-N_b(G_f),
\qquad
\Delta N_{nm} = N_{nm}(G_0)-N_{nm}(G_f).
\end{equation}
Positive values of $\Delta N_b$ and $\Delta N_{nm}$ indicate that boundary or non-manifold defects were removed. For a surface that has to bound a volume, acceptance requires $N_b(G_f)=N_{nm}(G_f)=0$. The changes in $N_f$ and $N_c$ do not carry a fixed sign convention. The face count can decrease when duplicate or redundant faces are removed, and the component count can increase when a non-manifold contact assembly is separated into several closed shells.

\paragraph{Preservation metrics.} These metrics are required because a repair that significantly changes an object may be unacceptable. We define the total surface area as
\begin{equation}
A(G)=\sum_{f\in F} \lvert f\rvert,
\end{equation}
where $\lvert f\rvert$ is the area of face $f$. The raw-to-final area ratio is
\begin{equation}
\rho_A(G_0,G_f) = \frac{A(G_f)}{A(G_0)}.
\end{equation}
For a repair, a value of $\rho_A$ close to one shows similar total area. For defeaturing, a larger area reduction is expected, but it must be accounted for by the audit of the removed features. When the raw surface contains duplicate triangles, the audit removes them before the areas are compared, and we refer to the result as the deduplicated raw surface.

When available, further preservation measures are reported, namely, the change of the bounding box, the fraction of retained faces or vertex coordinates, the distribution of component sizes, and the area fraction of the largest connected component. Note that a surface with zero boundary edges and zero non-manifold edges can still be unacceptable if the repair removed a large part of the object, filled an opening that had to stay open, or broke the object into pieces.

The topology and preservation record for a repaired geometry is
\begin{equation}
P_{\mathrm{top}}^{\rm pre}(G_0,G_f)
=
\left(
T(G_0),\,
T(G_f),\,
\rho_A
\right).
\end{equation}

This record, together with the preservation evidence described above, decides whether the result proceeds to meshing or returns to the repair loop.

\subsubsection{Similarity Metrics for the VPMR-Reference Set}
\label{sec:similarity_metrics}

For the VPMR-reference set (see \cref{tab:test_cases}), we compare the framework's repair and the published VPMR repair~\cite{zheng2024visualPreserving} against the same raw input. Our goal is to measure how far a repaired surface has moved from its raw input. We compute each metric twice: first, between the raw input $G_0$ and the output $G_f$; second between the raw input and the published VPMR output $G_r$. The two values are then compared with each other, which shows whether the \agentname output stays closer to the raw input than the VPMR output does. We use three similarity metrics, namely Hausdorff distance (HD), mean silhouette disagreement (MSD), and the peak signal-to-noise ratio (PSNR) of rendered views. The PSNR is computed from the same silhouettes as the MSD and carries nearly the same information. We keep it to compare with VPMR. All three metrics are computed with our own code, which applies the same views and the same surface sampling to $G_f$ and $G_r$. The comparison between the two outputs is therefore fair, but the absolute values differ from those reported in the VPMR paper, which were obtained with a different implementation.

The Hausdorff distance between two surfaces $G_a$ and $G_b$ is
\begin{equation}
\HD(G_a,G_b)
=
\max\!\left\{
\sup_{x\in G_a}\inf_{y\in G_b}\lVert x-y\rVert,\;
\sup_{y\in G_b}\inf_{x\in G_a}\lVert x-y\rVert
\right\},
\end{equation}
that is, the largest distance from a point of either surface to the other surface~\cite{huttenlocher1993hausdorff,cignoni1998metro}. This two-sided distance is called the Hausdorff distance in the tables below. We approximate it from points sampled on both surfaces. When it is used as a gate, it is divided by the diagonal of the bounding box of the raw input to make it dimensionless. We denote the normalized estimate by 
\begin{equation}
d_H^*=\HD(G_0,G_f)/\operatorname{diag}(G_0).
\end{equation}
The MSD is a simplified form of the light-field descriptor~\cite{chen2003lightfield}, which compares two shapes by the images rendered from a fixed set of views around them. The simplified form compares silhouettes only. Here, the silhouette of an object in a view is the black-and-white image in which a pixel is set when the object covers it and clear otherwise. Let $\mathcal{V}$ be the fixed set of views, $\Sigma_v(G)$ the silhouette of $G$ in view $v$, and $N_p$ the number of pixels of each image. The MSD is then
\begin{equation}
\MSD(G_a,G_b)
=
\frac{1}{|\mathcal{V}|}
\sum_{v\in\mathcal{V}}
\frac{\lVert \Sigma_v(G_a)-\Sigma_v(G_b)\rVert_1}{N_p},
\end{equation}
that is, the mean fraction of pixels in which the two silhouettes disagree, so a smaller value means closer agreement. Here $\lVert Z\rVert_1=\sum_{p=1}^{N_p}|Z_p|$ denotes the $\ell_1$ norm of $Z$. 

The PSNR~\cite{huynhthu2008psnr} is computed on the same silhouettes as
\begin{equation}
\PSNR(G_a,G_b)
=
\frac{1}{|\mathcal{V}|}
\sum_{v\in\mathcal{V}}
10\log_{10}\!\left(\frac{1}{\mathrm{MSE}\bigl(\Sigma_v(G_a),\Sigma_v(G_b)\bigr)}\right),
\end{equation}
where $\mathrm{MSE}$ is the mean squared error between the two images and the factor $10\log_{10}$ expresses the ratio in decibels (dB), so a larger value means closer agreement. For a view in which the two silhouettes coincide exactly, $\mathrm{MSE}=0$ and the summand is unbounded, so a single such view would make the mean over $\mathcal{V}$ infinite and uninformative. Therefore, in such a case, we set the per-view value to a finite $100$~dB, which lies above the maximum of
$10\log_{10}N_p$ that any non-identical pair of silhouettes can reach at our resolution. With this convention, an exact match still scores higher than any mismatch while the mean over views remains finite.

We compute HD, MSD, and PSNR using fixed sampling and rendering settings. For MSD and PSNR, we compare black-and-white silhouettes of the raw and repaired surfaces using the same viewing directions, image scale, and resolution, without perspective effects. We use 42 directions spread approximately evenly around the object in a Fibonacci-sphere arrangement.

The VPMR comparison tuple is written as

\begin{equation}
C_{\mathrm{VPMR}}(G_0,G_f,G_r)
=
\left(
\mathrm{HD}_f,\,
\mathrm{HD}_r,\,
\mathrm{MSD}_f,\,
\mathrm{MSD}_r,\,
\mathrm{PSNR}_f,\,
\mathrm{PSNR}_r
\right),
\end{equation}
The complete benchmark record for a case of the VPMR-reference set is therefore
\begin{equation}
\mathcal{B}(G_0,G_f,G_r)
=
\left(
P_{\mathrm{top}}^{\rm pre}(G_0,G_f),\,
C_{\mathrm{VPMR}}(G_0,G_f,G_r),\,
s
\right),
\end{equation}
where $s$ is the final decision status defined in \cref{sec:acceptance_criteria}, namely, accepted, topology-valid warning, rejected, or blocked.

For the paired comparison, we report how much closer to the raw input the selected output is than the VPMR output. For HD and MSD, the relative movement is
\begin{equation}
\label{eq:relative_movement}
	\mu_d
	=
	100
	\frac{
		d(G_0,G_r)-d(G_0,G_f)
	}{
		d(G_0,G_r)
	},
	\qquad
	d \in \{\mathrm{HD},\mathrm{MSD}\}.
\end{equation}
A positive $\mu_d$ means that the \agentname output is closer to the raw input than the VPMR output, and a negative value means the opposite. For PSNR, the movement is reported in decibels as
\begin{equation}
\label{eq:psnr_movement}
	\mu_{\mathrm{PSNR}}
	=
	\mathrm{PSNR}(G_0,G_f)
	-
	\mathrm{PSNR}(G_0,G_r).
\end{equation}

\subsubsection{Mesh Quality Metrics}
\label{sec:mesh_quality_metrics}

A surface that passes the checks of \cref{sec:topology_metrics} can be tetrahedralized and still lead to poorly shaped elements, which degrade the accuracy and the conditioning of a finite element analysis~\cite{cheng2012delaunay}. When the user request includes mesh generation, we report the tetrahedron count $N_t$, the number of inverted tetrahedra, and the minimum and mean values of the mean ratio~\cite{knupp2001quality}
\begin{equation}
q_{\mathrm{MR}}=
\frac{12(3V_t)^{2/3}}{\sum_{i=1}^{6}\ell_i^2},
\label{eq:mean_ratio}
\end{equation}
where $V_t$ is the volume of the tetrahedron and $\ell_i$ are its six edge lengths. The mean ratio lies in $(0,1]$ for nondegenerate tetrahedra, equals one for a regular tetrahedron, and tends to zero as the tetrahedron degenerates. It is a measure of the element quality. Since it is dimensionless, its values can be compared across geometries of different sizes. The same definition is used in all the test cases of this work. In the results sections that study geometry repair, we check that the repaired geometry is meshable, but do not impose requirements on the mesh quality. Mesh quality is studied separately in \cref{sec:case_studies,sec:assembly}, where we require $q_{\mathrm{MR}}>0.05$.

Inverted tetrahedra are identified separately. A tetrahedron with edge vectors $\mathbf{a}$, $\mathbf{b}$, and $\mathbf{c}$ from one vertex has the signed determinant $J=\det[\mathbf{a}\ \mathbf{b}\ \mathbf{c}]$, which equals six times its signed volume, so that $V_t=|J|/6$. A tetrahedron is valid when $J>0$ under the prescribed node ordering and inverted when $J<0$. A mesh is accepted only when it has no inverted tetrahedra and satisfies the quality requirements established by the minimum acceptable value of $q_{\mathrm{MR}}$.

\subsection{Acceptance Criteria}
\label{sec:acceptance_criteria}

The outcome of a run is reported with one of four decision statuses. %
A result is \emph{accepted} when every condition declared in the run specification passes, namely, the topology, preservation, task-completion, mesh-quality, and artifact conditions that apply to the requested output. %
A \emph{topology-valid warning} denotes a candidate that is closed and edge-manifold in the sense of \cref{sec:topology_metrics} but whose acceptability is unresolved. %
A result is \emph{rejected} when a declared condition fails. Finally, a run is \emph{blocked} when it ends by one of the audited stopping conditions of \cref{sec:execution_loop}. %

The run specification of \cref{sec:execution_loop} is written from the request before the geometry is modified, so the conditions of a case are declared before its result is known. The numerical bounds of these conditions are set by the user in the request, not by the agent. The comparison with the published VPMR repairs of \cref{sec:similarity_metrics} is not an acceptance condition, since it is computed after the run and does not change the recorded decision.

The three groups of test cases differ only in which conditions apply, since the request asks for a different operation in each group. In the repair tasks, the output has to be topology-clean in the sense of \cref{sec:topology_metrics} and has to preserve the input object. For the raw-STL set, a model is accepted as \meshready{} only if it passes three conditions simultaneously: (1) The repaired surface must be topology-clean, as defined in \cref{sec:topology_metrics}, and have no self-intersection. (2) Its Hausdorff distance to the raw input, normalized by the bounding-box diagonal as in \cref{sec:similarity_metrics}, must not exceed $0.05$, and its surface-area ratio $\rho_A$ must be at least $0.90$. (3) The repaired surface must be meshable, with no requirement on the mesh quality. Each failed condition is recorded by name. In the targeted-defeaturing tasks, the conditions are the absence of the targeted features, the retention of the protected geometry, the bounded change in surface area and volume, and the export of every removed piece for review. In the assembly task, the conditions are the resolution of every measured contact and the containment of the parts as requested. In all three groups, a requested volume mesh has to satisfy the conditions of \cref{sec:mesh_quality_metrics}.

\section{Repair of Faulty Surfaces}
\label{sec:results_faulty_cad}

In this section, we evaluate \agentname on the repair group of \cref{sec:test_cases}, which consists of the VPMR-reference set, the raw-STL set, and the chick embryo yolk sac. The user request is to repair the faulty polygon geometry while preserving the intended object and producing a watertight surface suitable for meshing. Because the test is about repair, we verified that the repaired geometry was meshable, but we did not enforce any quality threshold on the mesh. Mesh quality is studied separately in \cref{sec:case_studies,sec:assembly}. The selected outputs within each set are evaluated against the acceptance criteria of \cref{sec:acceptance_criteria}.

\subsection{VPMR-Reference Set}
\label{sec:vpmr_comparison}
\label{sec:benchmark_setup}

In this subsection, we compare the outputs selected by \agentname for the VPMR-reference set with the published VPMR outputs. %
The cases are referred to by their VPMR identifiers, which are listed in \cref{app:vpmr_identifiers}.

\subsubsection{Acceptance and Topology}
\label{sec:faulty_summary}

\Cref{tab:faulty_acceptance} summarizes the acceptance outcomes.
\begin{table}[pos=htbp]
\centering
\footnotesize
\setlength{\tabcolsep}{4pt}
\renewcommand{\arraystretch}{0.92}
\caption{Outcomes for the 41 VPMR-reference geometries: (a) acceptance outcomes and (b) aggregate raw-to-final topology change over the 35 selected outputs, with non-manifold edges counted on the raw OBJ connectivity and the relative change in the last column.}
\label{tab:faulty_acceptance}
\begin{subtable}[t]{0.44\linewidth}
\centering
\caption{Acceptance outcomes.}
\begin{tabularx}{\linewidth}{@{}Xrr@{}}
\toprule
Outcome & Count & Percent \\
\midrule
Accepted & 35 & 85.4\% \\
 Preservation rejection (case 070) & 1 & 2.4\% \\
Topology-valid warning & 1 & 2.4\% \\
Rejected or blocked & 4 & 9.8\% \\
\bottomrule
\end{tabularx}
\end{subtable}\hfill
\begin{subtable}[t]{0.53\linewidth}
\centering
\caption{Aggregate topology change.}
\begin{tabularx}{\linewidth}{@{}Xrrr@{}}
\toprule
Quantity & Raw & Final & Change \\
\midrule
Non-manifold edges & 207017 & 0 & $-100\%$ \\
Boundary edges & 2908 & 0 & $-100\%$ \\
Face records & 346735 & 209466 & $-39.6\%$ \\
Connected components & 1432 & 1655 & $+15.6\%$ \\
\bottomrule
\end{tabularx}
\end{subtable}
\end{table}
\agentname produces acceptable repairs for 35 of the 41 benchmark cases ($85.4\%$). Thus, 35 outputs are selected, and \cref{tab:faulty_acceptance}(b) reports their aggregate topology change. The other six cases are not selected. Case 070 fails preservation and is not counted as a successful repair. Of the remaining cases, one reaches a topology-valid state but does not satisfy the required preservation evidence, while four are rejected or blocked.

\subsubsection{Similarity to the Raw Input}
\label{sec:metric_movement}

\Cref{tab:metric_movement} reports the movement of the selected outputs relative to the VPMR outputs over the 28 paired cases. The other seven selected cases are not available for comparison in the VPMR dataset. Note that a repair whose HD, MSD, or PSNR is worse than that of the VPMR output is not a failed repair. As stated in \cref{sec:acceptance_criteria}, the comparison with VPMR is not an acceptance condition.

\begin{table}[pos=htbp]
\centering
\footnotesize
\setlength{\tabcolsep}{4pt}
\renewcommand{\arraystretch}{0.92}
\caption{Metric movement of the selected outputs relative to the VPMR outputs over the 28 paired cases. The median and mean summarize $\mu_{\HD}$ and $\mu_{\MSD}$ [Eq.~\eqref{eq:relative_movement}] in percent and $\mu_{\PSNR}$ [Eq.~\eqref{eq:psnr_movement}] in decibels. Positive, zero, and negative values denote better, equal, and worse agreement with the raw input, respectively.}
\label{tab:metric_movement}
\begin{tabular*}{\linewidth}{@{\extracolsep{\fill}}lrrr@{}}
\toprule
Metric & Paired cases & Median improvement & Mean improvement \\
\midrule
HD & 28 & $31.81\%$ & $25.92\%$ \\
MSD & 28 & $-3.67\%$ & $-8.81\%$ \\
PSNR & 28 & $-0.2856$~dB & $-0.3704$~dB \\
\bottomrule
\end{tabular*}
\end{table}

HD improves in 22 of the 28 paired cases, with a median improvement of $31.81\%$ and a mean improvement of $25.92\%$; see \cref{tab:metric_movement}. MSD is worse in 23 cases, with a median improvement of $-3.67\%$ and a mean improvement of $-8.81\%$, and PSNR is worse in 21 cases, with a median improvement of $-0.2856$~dB and a mean improvement of $-0.3704$~dB. Thus, the outputs of \agentname{} are closer to the raw surfaces than the VPMR repairs under HD in most cases, while their rendered silhouettes differ more.

\subsubsection{Representative Cases}
\label{sec:representative_faulty_cases}
\begin{figure}[pos=htbp]
\centering
\makebox[0.30\linewidth][c]{\small Case 070}\hspace{0.03\linewidth}\makebox[0.30\linewidth][c]{\small Case 077}\hspace{0.03\linewidth}\makebox[0.30\linewidth][c]{\small Case 081}\par\vspace{0.4em}
\begin{subfigure}[b]{0.30\linewidth}
\centering
\includegraphics[width=\linewidth]{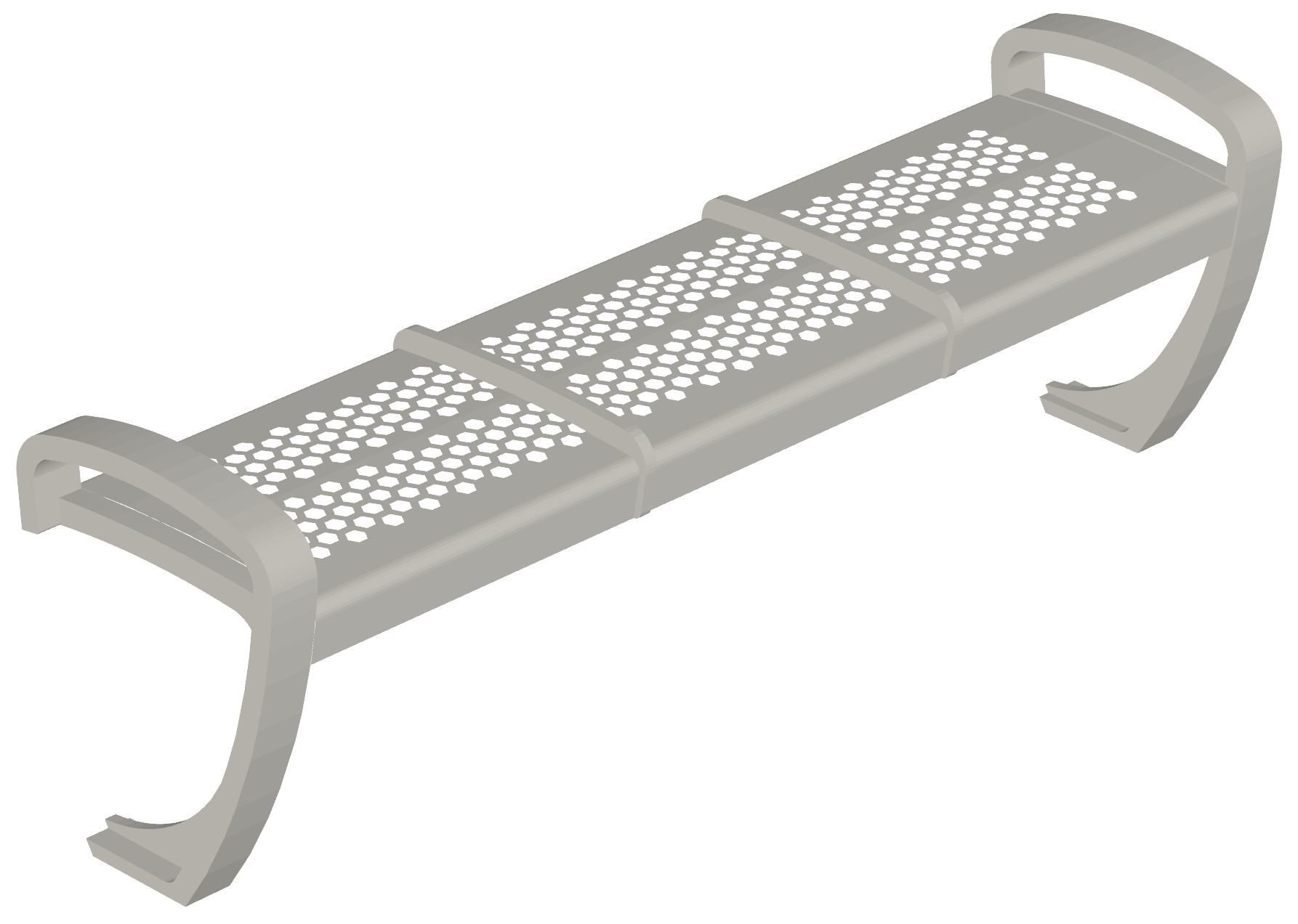}
\caption{}
\end{subfigure}\hspace{0.03\linewidth}
\begin{subfigure}[b]{0.30\linewidth}
\centering
\includegraphics[width=\linewidth]{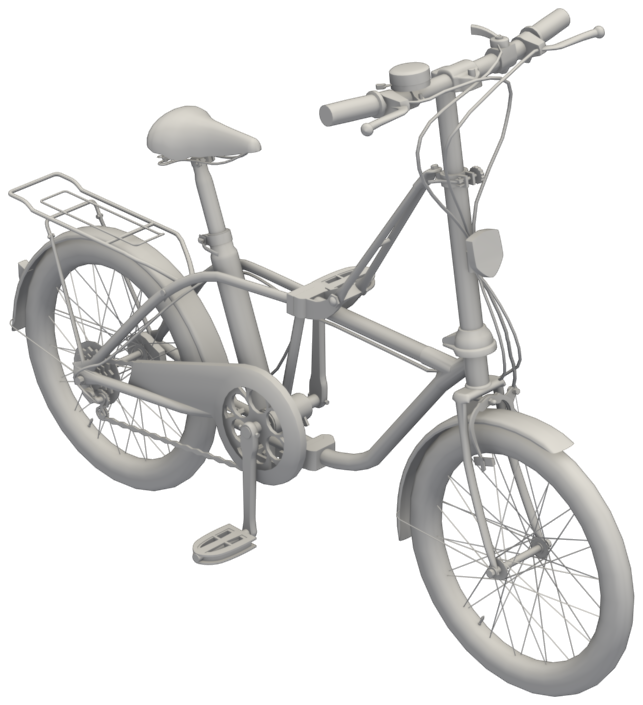}
\caption{}
\end{subfigure}\hspace{0.03\linewidth}
\begin{subfigure}[b]{0.30\linewidth}
\centering
\includegraphics[width=\linewidth]{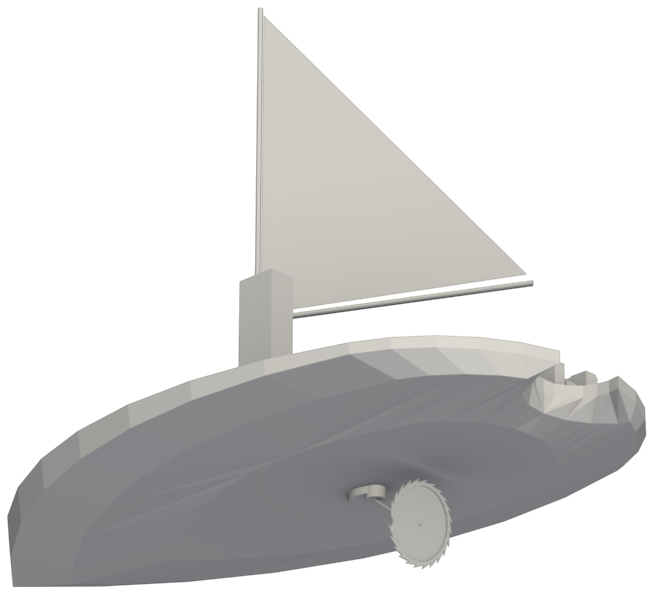}
\caption{}
\end{subfigure}

\vspace{0.6em}
\begin{subfigure}[b]{0.30\linewidth}
\centering
\includegraphics[width=\linewidth]{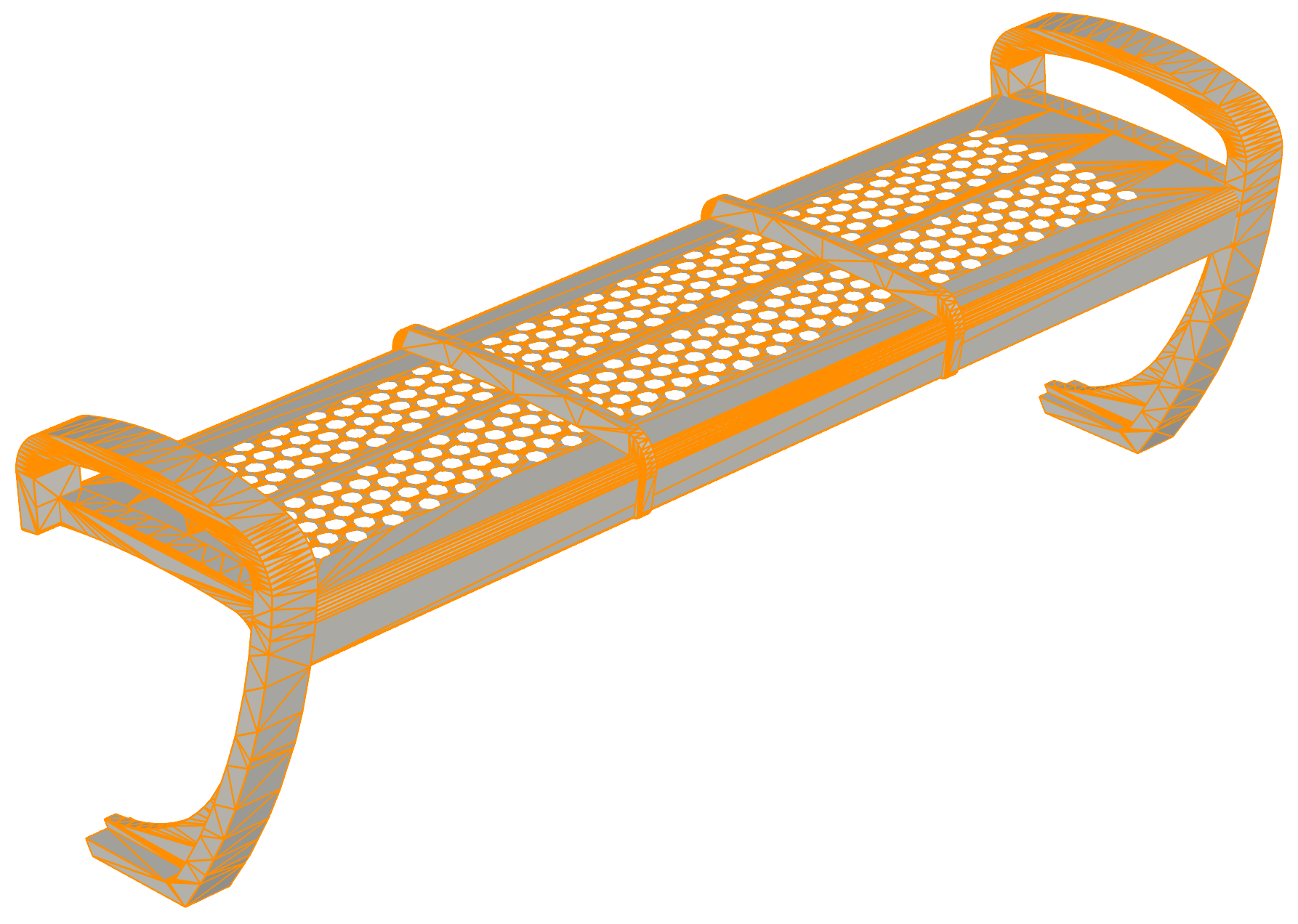}
\caption{}
\end{subfigure}\hspace{0.03\linewidth}
\begin{subfigure}[b]{0.30\linewidth}
\centering
\includegraphics[width=\linewidth]{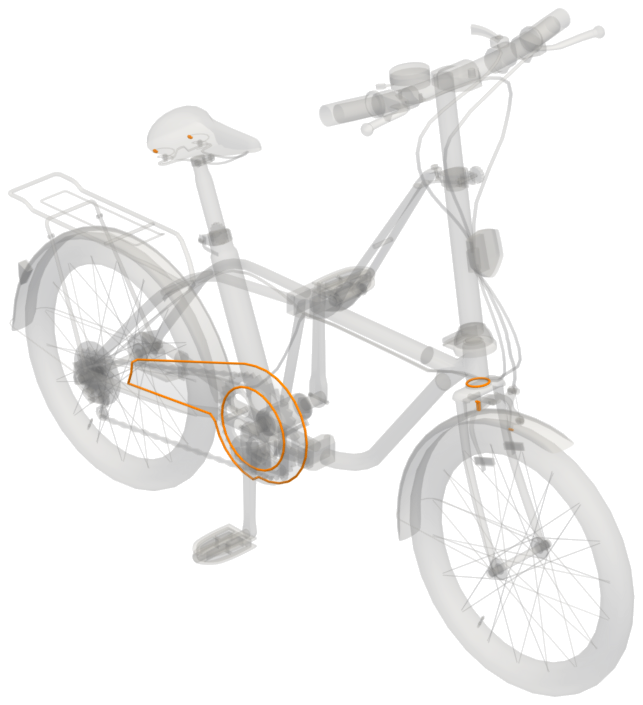}
\caption{}
\end{subfigure}\hspace{0.03\linewidth}
\begin{subfigure}[b]{0.30\linewidth}
\centering
\includegraphics[width=\linewidth]{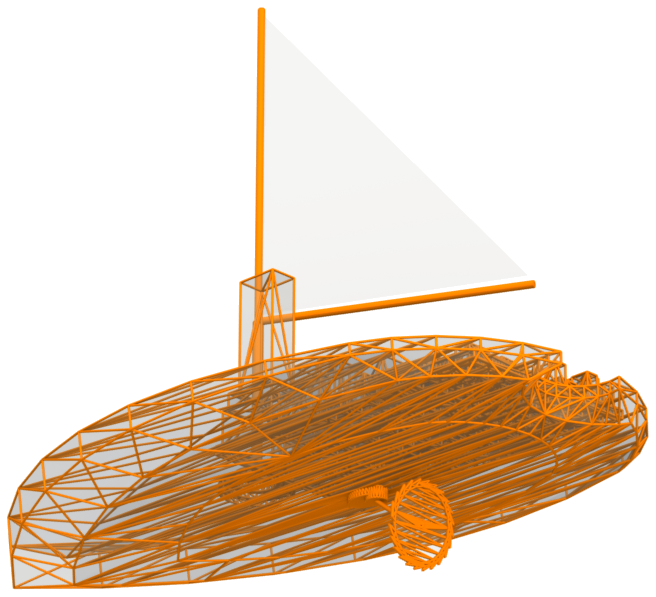}
\caption{}
\end{subfigure}

\vspace{0.6em}
\begin{subfigure}[b]{0.30\linewidth}
\centering
\includegraphics[width=\linewidth]{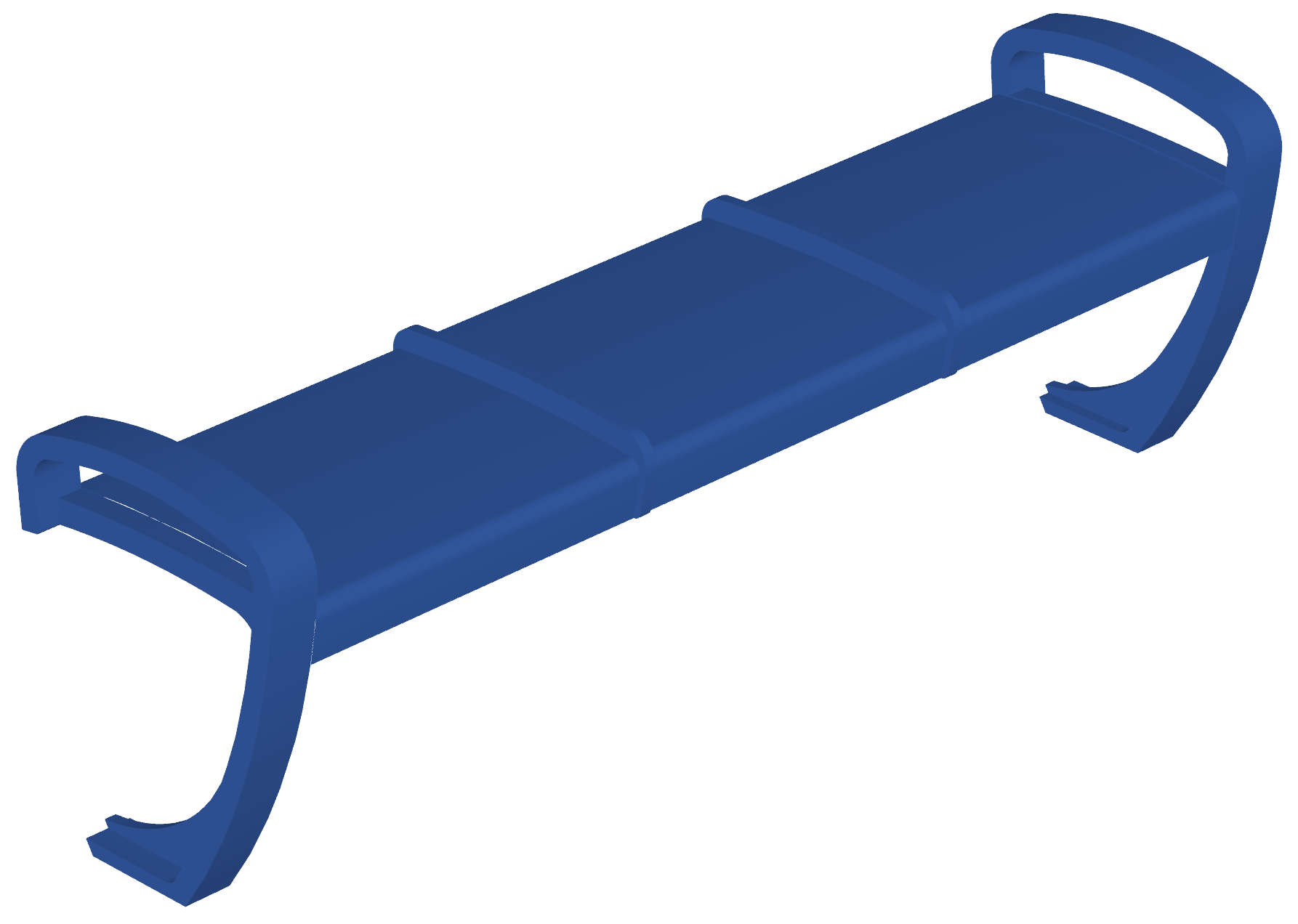}
\caption{}
\end{subfigure}\hspace{0.03\linewidth}
\begin{subfigure}[b]{0.30\linewidth}
\centering
\includegraphics[width=\linewidth]{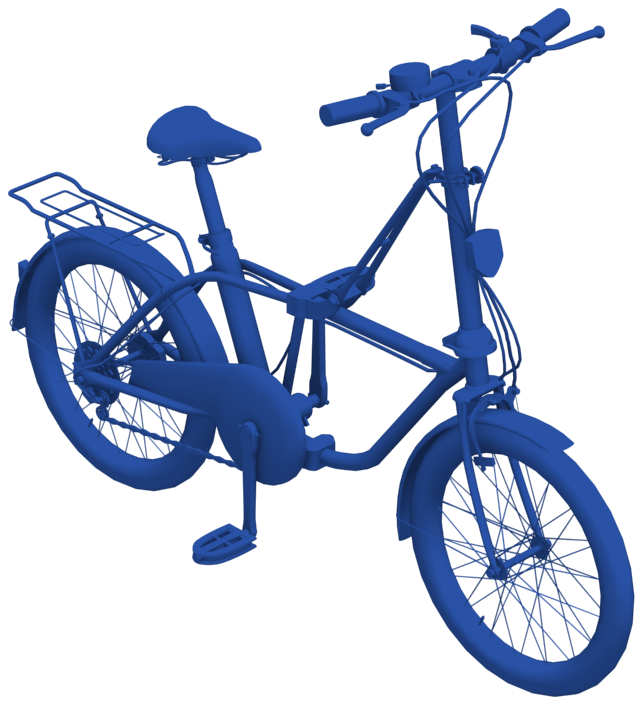}
\caption{}
\end{subfigure}\hspace{0.03\linewidth}
\begin{subfigure}[b]{0.30\linewidth}
\centering
\includegraphics[width=\linewidth]{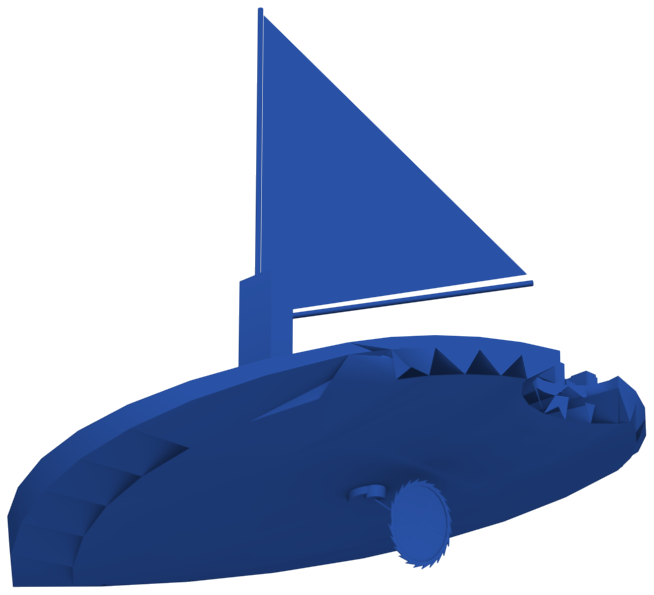}
\caption{}
\end{subfigure}
\caption{(Color online) Representative repairs of the VPMR-reference set, one case per column. (a)--(c): raw inputs of cases 070, 077, and 081 in grey. (d)--(f): the same inputs with their defect edges drawn as orange tubes, namely, $6{,}744$ non-manifold edges in case 070, $140$ boundary edges in case 077, and $9{,}215$ non-manifold edges in case 081. (g)--(i): the \agentname outputs in blue. In case 070 the non-manifold edges extend over the whole surface, and panel (g) is the rejected candidate, in which the perforations of the seat are closed. In case 077 the boundary edges are confined to the chain guard and the crank, with a few at the saddle and the front fork, and the closure keeps $99.7\%$ of the faces. In case 081 the non-manifold edges cover the hull while the sail is clean, and the repair returns a topology-clean surface with $55\%$ of the raw faces. The three displayed outputs have zero boundary and non-manifold edges.}
\label{fig:vpmr_representative_cases}
\end{figure}

We select three cases of the VPMR-reference set. In case 070, the candidates generated by \agentname fail the preservation review. In case 077, \agentname closes the 140 boundary edges, and the output has $57{,}054$ faces against $57{,}224$ in the raw input. In case 081, \agentname removes all $9{,}215$ non-manifold edges, and the repair is accepted. The output has three small additional components, and its MSD and PSNR are worse than those of VPMR. \Cref{fig:vpmr_representative_cases} shows, for each case, the raw input, the same input with its defect edges marked, and the \agentname output. \Cref{tab:representative_faulty} lists the topology counts, the similarity metrics, and the decision for these outputs. Note that the defect edges are drawn on the raw input only, since the displayed outputs have zero boundary and zero non-manifold edges under the same checks.

\begin{table}[pos=htbp]
\centering
\footnotesize
\setlength{\tabcolsep}{4pt}
\renewcommand{\arraystretch}{0.92}
\caption{Representative repairs of the VPMR-reference set. Top block: raw and framework-candidate topology counts. Middle block: similarity metrics of the \agentname output and the VPMR output against the raw input under the same evaluator, where $\mu_{\HD}$ is the relative movement [Eq.~\eqref{eq:relative_movement}] in percent; a positive value means that the \agentname output is closer to the raw input than the VPMR output. Bottom block:  decision.}
\label{tab:representative_faulty}

\begin{tabular*}{\linewidth}{@{\extracolsep{\fill}}lrrrrrr@{}}
\toprule
& \multicolumn{2}{c}{Case 070}
& \multicolumn{2}{c}{Case 077}
& \multicolumn{2}{c@{}}{Case 081} \\
\cmidrule(lr){2-3}\cmidrule(lr){4-5}\cmidrule(l){6-7}
Topology & raw & candidate & raw & final & raw & final \\
\midrule
Faces & 10532 & 7388 & 57224 & 57054 & 12810 & 7076 \\
Connected components & 6 & 6 & 294 & 294 & 4 & 7 \\
Boundary edges $N_b$ & 0 & 0 & 140 & 0 & 0 & 0 \\
Non-manifold edges $N_{nm}$ & 6744 & 0 & 0 & 0 & 9215 & 0 \\
\midrule
Similarity metric & Candidate & VPMR & \agentname & VPMR & \agentname & VPMR \\
\midrule
$d_H^*$ & 0.03348 & 0.00583 & 0.01200 & 0.01261 & 0.01778 & 0.02315 \\
MSD & 0.000637 & 0.000595 & 0.001238 & 0.001208 & 0.001087 & 0.000892 \\
PSNR (dB) & 34.39 & 34.85 & 29.67 & 29.70 & 29.79 & 30.71 \\
$\mu_{\HD}$ & \multicolumn{2}{c}{$-473.9\%$}
& \multicolumn{2}{c}{$+4.9\%$}
& \multicolumn{2}{c@{}}{$+23.2\%$} \\
\midrule
Decision
& \multicolumn{2}{>{\raggedright\arraybackslash}p{0.213\linewidth}}{Rejected: loss of intended perforations}
& \multicolumn{2}{>{\raggedright\arraybackslash}p{0.213\linewidth}}{Accepted}
& \multicolumn{2}{>{\raggedright\arraybackslash}p{0.213\linewidth}}{Accepted} \\
\bottomrule
\end{tabular*}
\end{table}

Case 070 illustrates a preservation failure despite the removal of the edge defects. The raw geometry contains 6 connected components and 6,744 non-manifold edges. Although the \agentname generated candidates eliminate the non-manifold edges, the strongest candidate increases the surface area by approximately $92.2\%$ relative to the deduplicated raw surface. Inspection of the resulting geometry, shown in \cref{fig:vpmr_representative_cases}(g), reveals that several openings between thin structural members were unintentionally closed, substantially altering the porous structure of the original model. Consequently, the generated repair was rejected.

Case 077 starts from a raw geometry with 140 boundary edges and 294 components. The selected output closes all boundary edges while keeping the 294 components and $99.7\%$ of the faces. HD improves by $4.9\%$ relative to the VPMR output, while MSD is $2.5\%$ higher and PSNR is $0.03$~dB lower. The repair is accepted. The mixed similarity results are reported separately as a post-run comparison.

Case 081 starts with 9{,}215 non-manifold edges and 4 components, and the selected output has 0 non-manifold edges, 7 components, and $55\%$ of the raw faces. HD improves by $23.2\%$ relative to the VPMR output, while MSD is $22\%$ higher and PSNR is $0.92$~dB lower. The repair is accepted. The three additional components have 4, 4, and 6 faces. The published VPMR repair remains closer to the raw input under MSD and PSNR despite the improvement in HD.

\subsection{Raw-STL Set}
\label{sec:faulty_meshready}

In this subsection, we evaluate whether the framework can repair and tetrahedralize the 100 models of the raw-STL set described in \cref{sec:test_cases}. A model is accepted as \meshready{} only if it passes the three conditions of \cref{sec:acceptance_criteria}. Of the 100 models, $84$ satisfy all conditions.
\Cref{tab:thingi_inventory} of \cref{app:thingi_identifiers} lists every model by outcome.

\begin{figure}[pos=htbp]
\centering
\begin{subfigure}[t]{0.23\linewidth}
\centering
\includegraphics[width=\linewidth]{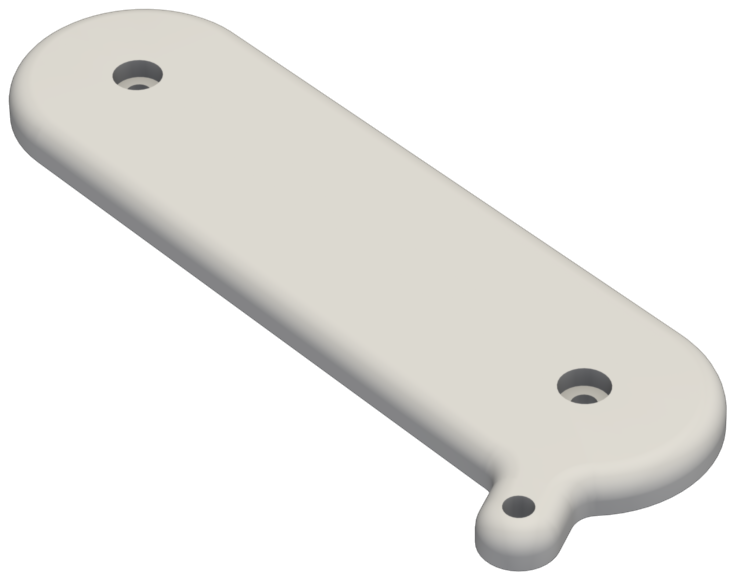}
\caption{}
\end{subfigure}\hspace{0.02\linewidth}\begin{subfigure}[t]{0.23\linewidth}
\centering
\includegraphics[width=\linewidth]{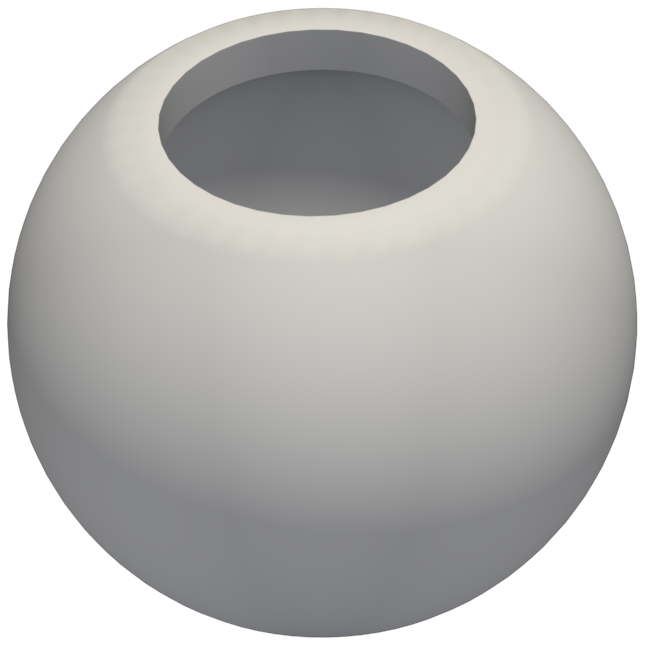}
\caption{}
\end{subfigure}\hspace{0.02\linewidth}\begin{subfigure}[t]{0.23\linewidth}
\centering
\includegraphics[width=\linewidth]{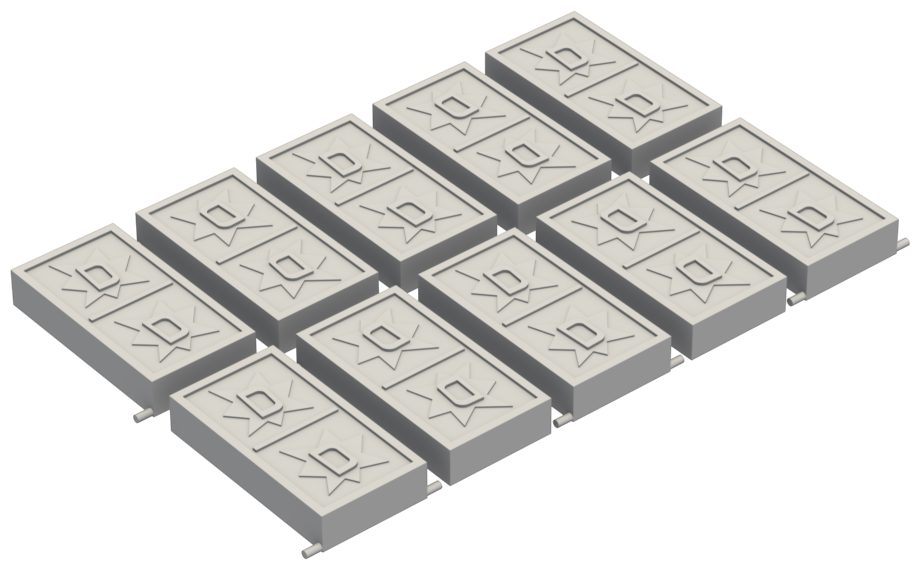}
\caption{}
\end{subfigure}\hspace{0.02\linewidth}\begin{subfigure}[t]{0.23\linewidth}
\centering
\includegraphics[width=\linewidth]{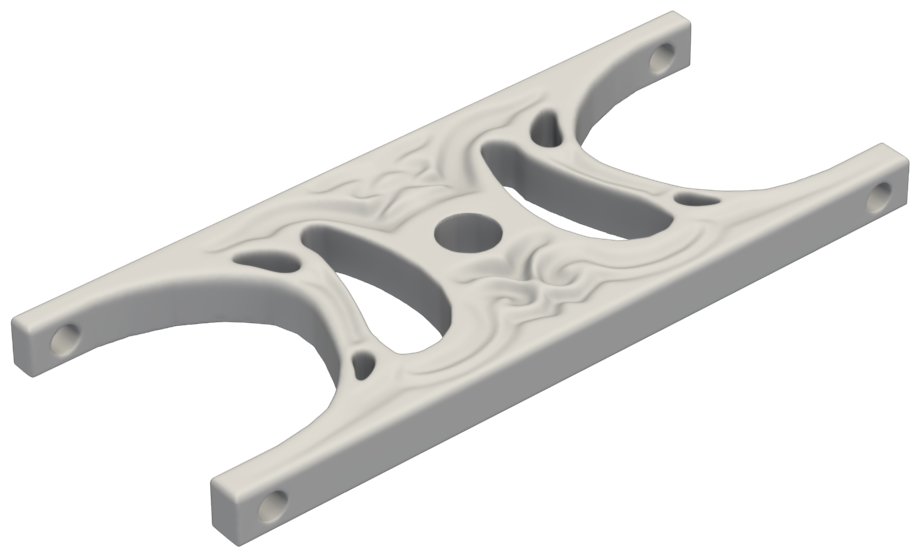}
\caption{}
\end{subfigure}

\vspace{0.3em}
\begin{subfigure}[t]{0.23\linewidth}
\centering
\includegraphics[width=\linewidth]{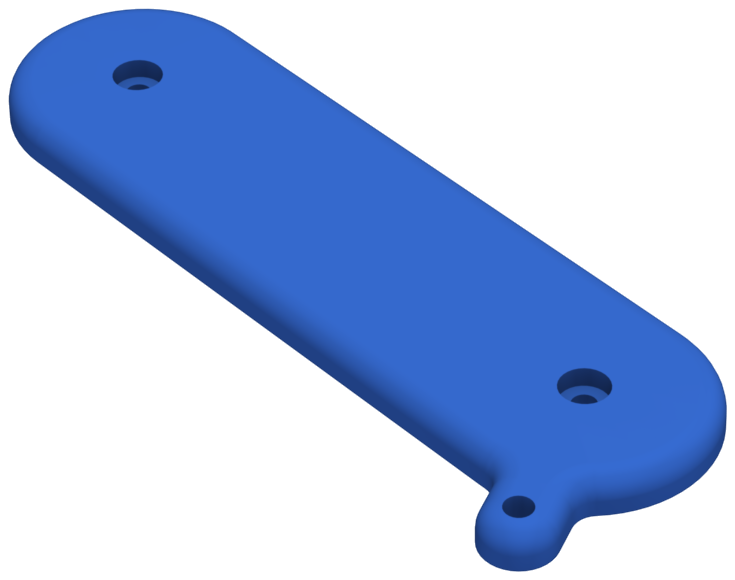}
\caption{}
\end{subfigure}\hspace{0.02\linewidth}\begin{subfigure}[t]{0.23\linewidth}
\centering
\includegraphics[width=\linewidth]{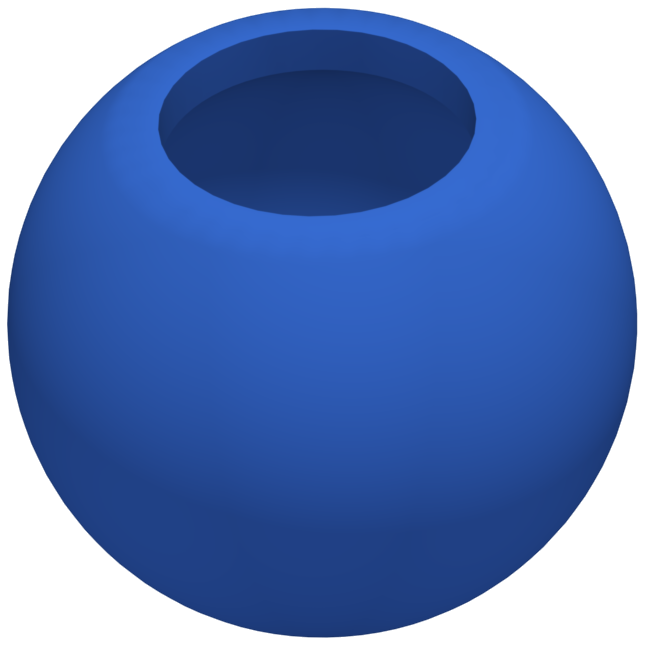}
\caption{}
\end{subfigure}\hspace{0.02\linewidth}\begin{subfigure}[t]{0.23\linewidth}
\centering
\includegraphics[width=\linewidth]{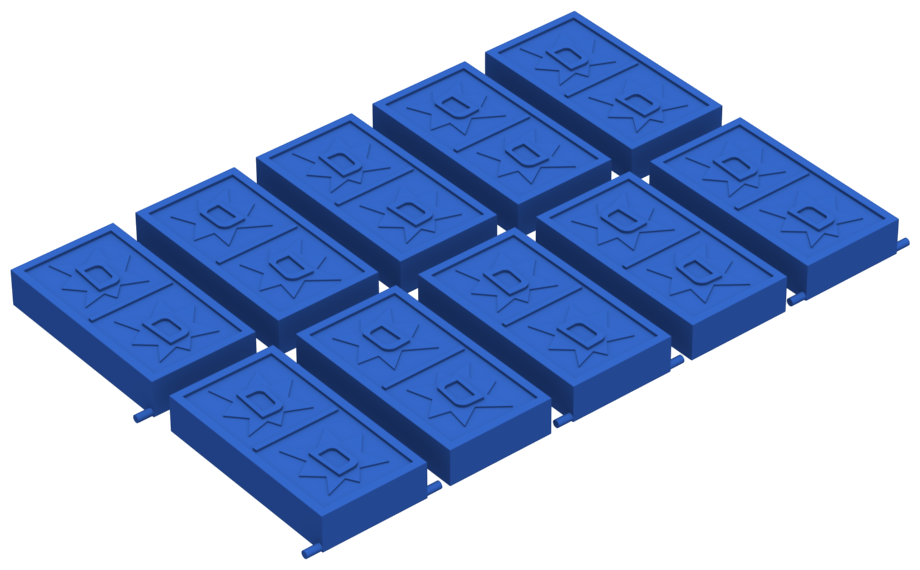}
\caption{}
\end{subfigure}\hspace{0.02\linewidth}\begin{subfigure}[t]{0.23\linewidth}
\centering
\includegraphics[width=\linewidth]{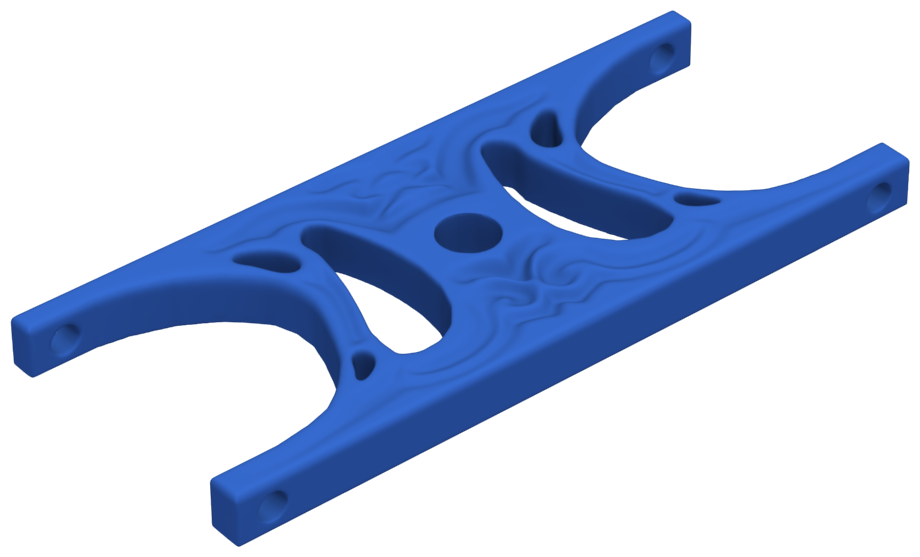}
\caption{}
\end{subfigure}
\caption{(Color online) Representative accepted models of the raw-STL set, one geometry per column, with all panels of a column rendered from the same camera. (a)--(d): raw STL inputs of models 1018276, 49382, 96957, and 80761 in grey. (e)--(h): the repaired surfaces in blue, which pass the topology, exact self-intersection, area-preservation, and Hausdorff gates before tetrahedralization. The four models span a thin plate, a smooth shell, an array of small blocks, and a thin bracket with cutouts.}

\label{fig:thingi_meshready_case}
\end{figure}

\cref{fig:thingi_meshready_case} shows representative accepted surfaces. The models shown span a thin plate, a smooth shell, an array of small blocks, and a thin bracket with cutouts. Of the 16 models that are not accepted, one produces a tetrahedral mesh, but its area ratio of $0.875815$ is below the required bound of $0.90$. Fourteen models are not accepted because of residual surface defects, excessive geometric change, or failure to produce a full-body mesh. The remaining model exhausted the run budget before a terminal status was recorded, so it is kept separate from both the accepted and the rejected outcomes.

\subsection{Chick Embryo Yolk Sac}
\label{sec:egg_yolk}
The input is the yolk sac of a chick embryo~\cite{srinivasan2026interstitial}, segmented into a vascular solid and an enclosing solid whose nonvascular portion represents the surrounding tissue. Here, the two solids are called the inner (vasculature) and the outer (mesoderm) solid, respectively. Neither input surface is closed. The vascular surface has $658$ boundary loops, $9$ connected components, and $4$ non-manifold edges, while the enclosing surface has $885$ boundary loops; see \cref{tab:egg_yolk}. The vascular surface carries fine vessels that a global repair would erase, so the framework has to close the surfaces without removing anything. The user request is to process an inside/outside biological geometry with fine vessel structures, repair the inner and outer solids separately, preserve the vessel-like features, and generate watertight volume meshes for each solid that are conforming at the interface between them.

The framework repairs each solid locally to preserve its geometric features. The repair combines welding with a PyMeshFix pass. Both solids close to watertight, edge-manifold surfaces with no self-intersections detected by the PyMeshLab, PyMeshFix, and MeshLib audits, while retaining their raw geometry. As shown in \cref{tab:egg_yolk}, the surface-area ratios are $1.005$ and $1.004$, the face-count ratios are at unity, the maximum per-axis extent change is $0.085\%$, and the  Hausdorff distance is below $1.9\%$ of the bounding-box diagonal.

The vascular solid tetrahedralizes directly from its repaired surface. In contrast, the repaired surface of the enclosing solid is initially rejected because it failed the self-intersection test of TetGen. The rejection occurred after the model passed every PyMeshLab, PyMeshFix, and MeshLib self-intersection audit, including the collision test that counts touching triangles. The available audits do not establish the cause of the disagreement. Because TetGen could not mesh the enclosing solid, the framework simplified both surfaces using MeshLib's quadric decimation~\cite{garland1997qem} and verified that the geometry was not altered. The decimated surfaces lie within a Hausdorff distance of $0.021\%$ of the bounding-box diagonal from the full-density repaired surfaces, conserve the surface area to within $0.32\%$, and conserve every per-axis extent to within $0.3\%$, so the thin vessel dimension is preserved.

\begin{figure}[pos=htbp]
\centering
\begin{subfigure}[t]{0.47\linewidth}
\centering
\begin{tikzpicture}
\node[anchor=south west, inner sep=0] (rawimg) at (0,0) {\includegraphics[width=\linewidth]{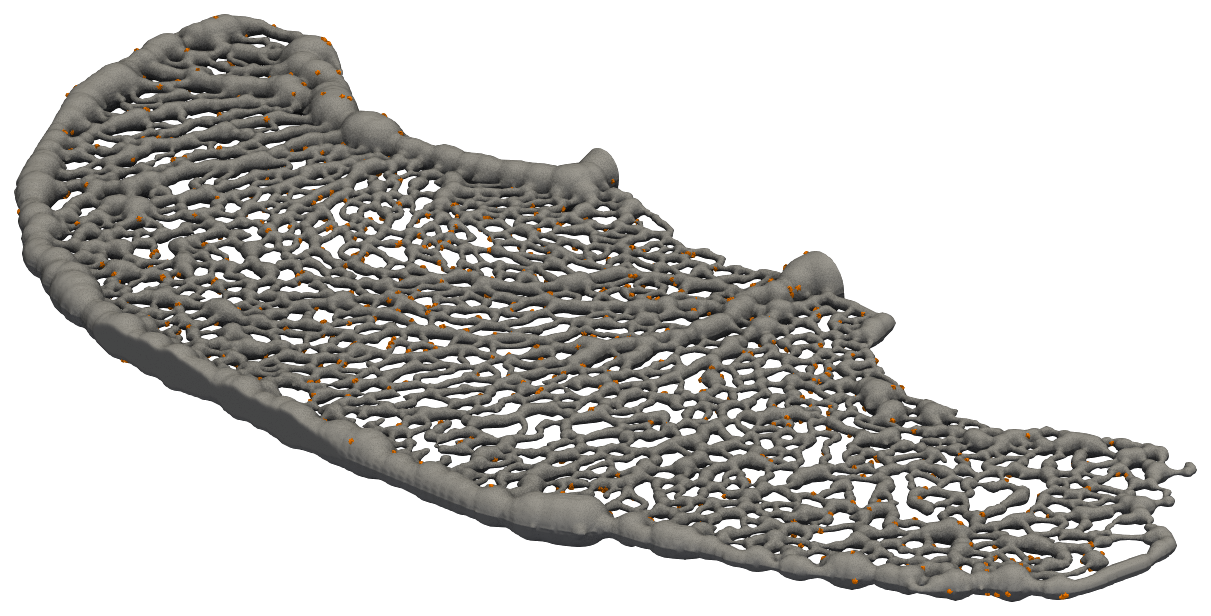}};
\useasboundingbox (rawimg.south west) rectangle (rawimg.north east);
\begin{scope}[x={(rawimg.south east)}, y={(rawimg.north west)}]
\node[anchor=north east, inner sep=0] (inset) at (1,1) {\includegraphics[width=0.30\linewidth]{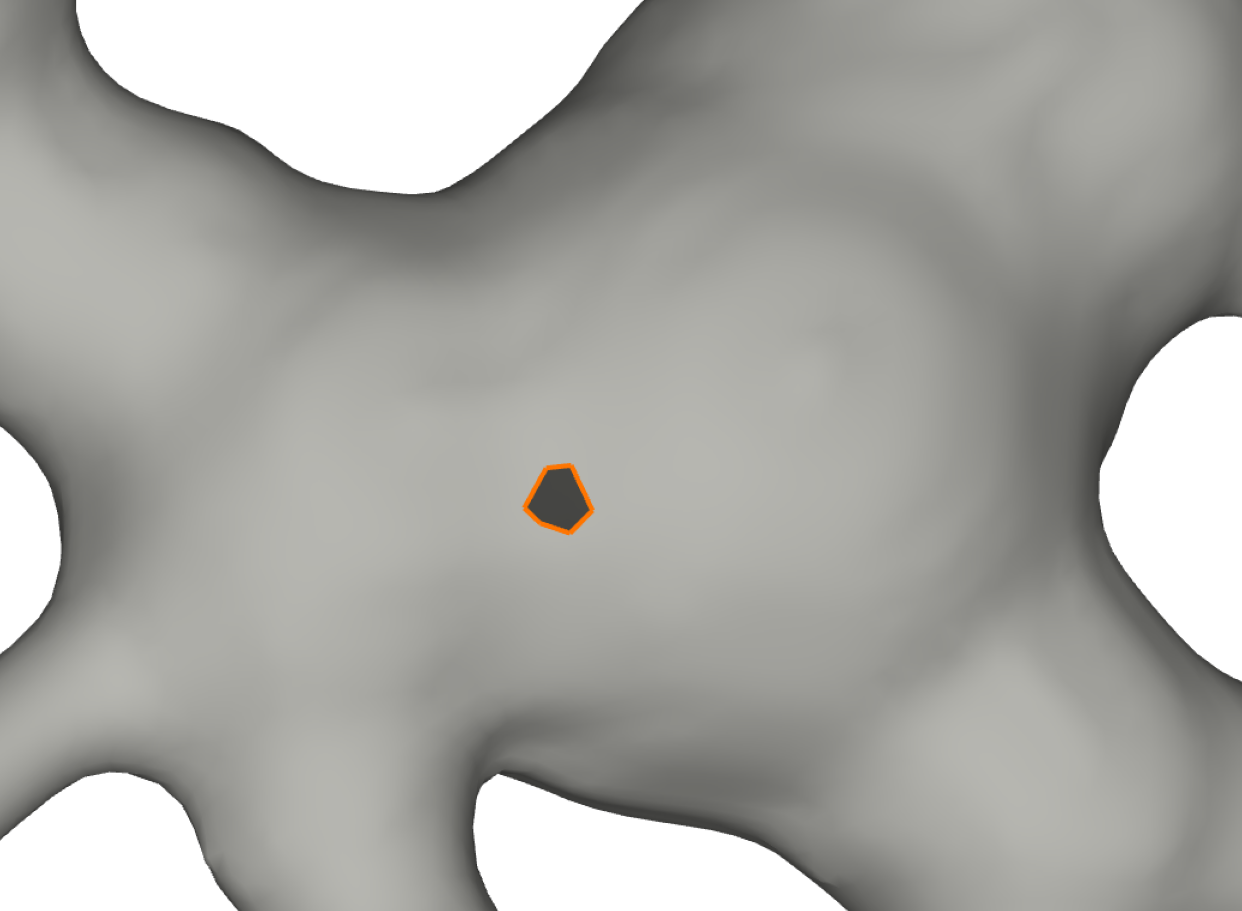}};
\draw[black, line width=0.4pt] (inset.south west) rectangle (inset.north east);
\draw[black, line width=0.4pt] (0.560,0.291) rectangle (0.623,0.394);
\draw[black, line width=0.3pt] (0.560,0.394) -- (inset.south west);
\draw[black, line width=0.3pt] (0.623,0.394) -- (inset.south east);
\begin{scope}[shift={(inset.south west)}, x={($(inset.south east)-(inset.south west)$)}, y={($(inset.north west)-(inset.south west)$)}]
\draw[black, line width=1.0pt] (0.07,0.075) -- (0.2326,0.075);
\node[anchor=south west, inner sep=0pt, font=\sffamily\scriptsize] at (0.07,0.11) {50\,$\mu$m};
\end{scope}
\end{scope}
\end{tikzpicture}
\caption{}
\end{subfigure}\hspace{0.04\linewidth}\begin{subfigure}[t]{0.47\linewidth}
\centering
\includegraphics[width=\linewidth]{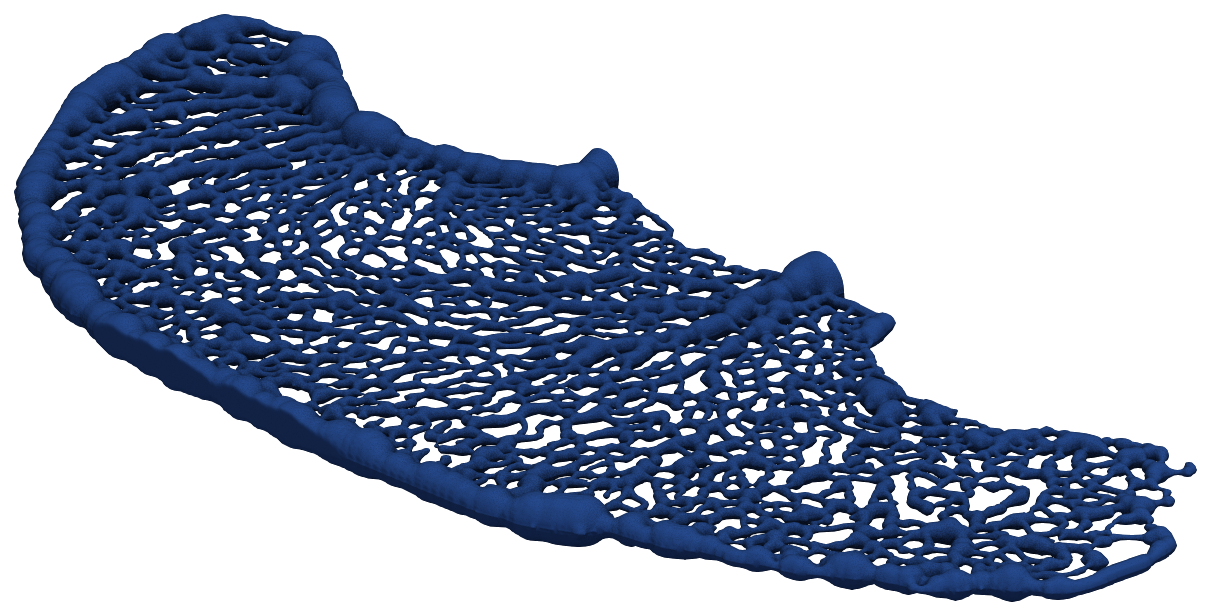}
\caption{}
\end{subfigure}

\vspace{0.3em}
\begin{subfigure}[t]{0.62\linewidth}
\centering
\includegraphics[width=\linewidth]{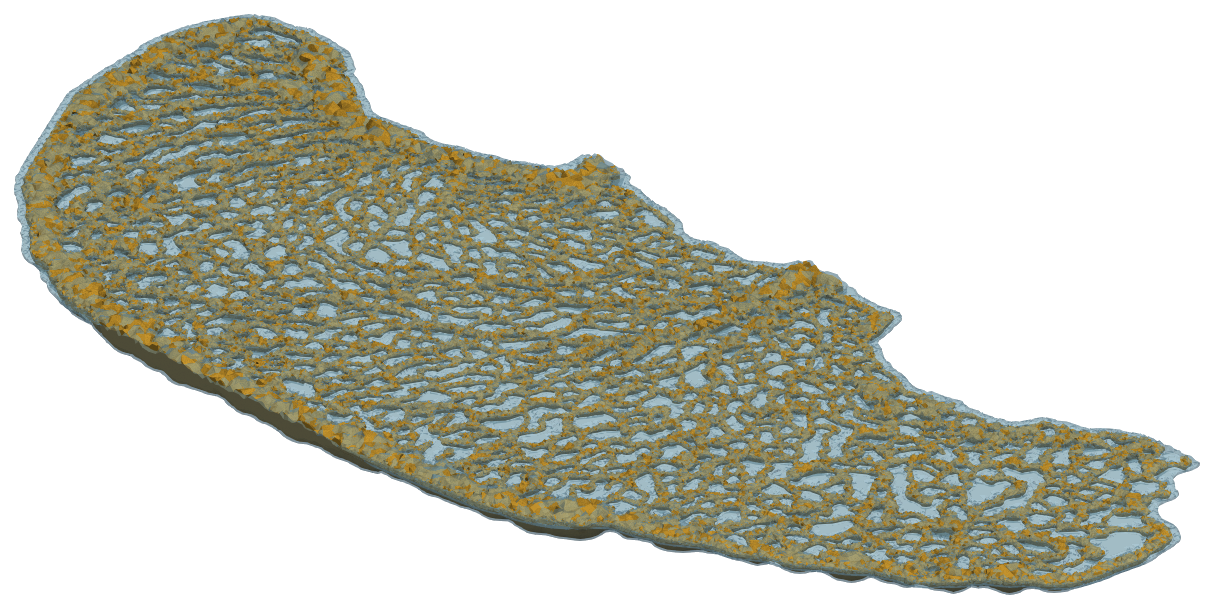}
\caption{}
\end{subfigure}\hspace{0.03\linewidth}\begin{subfigure}[t]{0.31\linewidth}
\centering
\includegraphics[width=\linewidth]{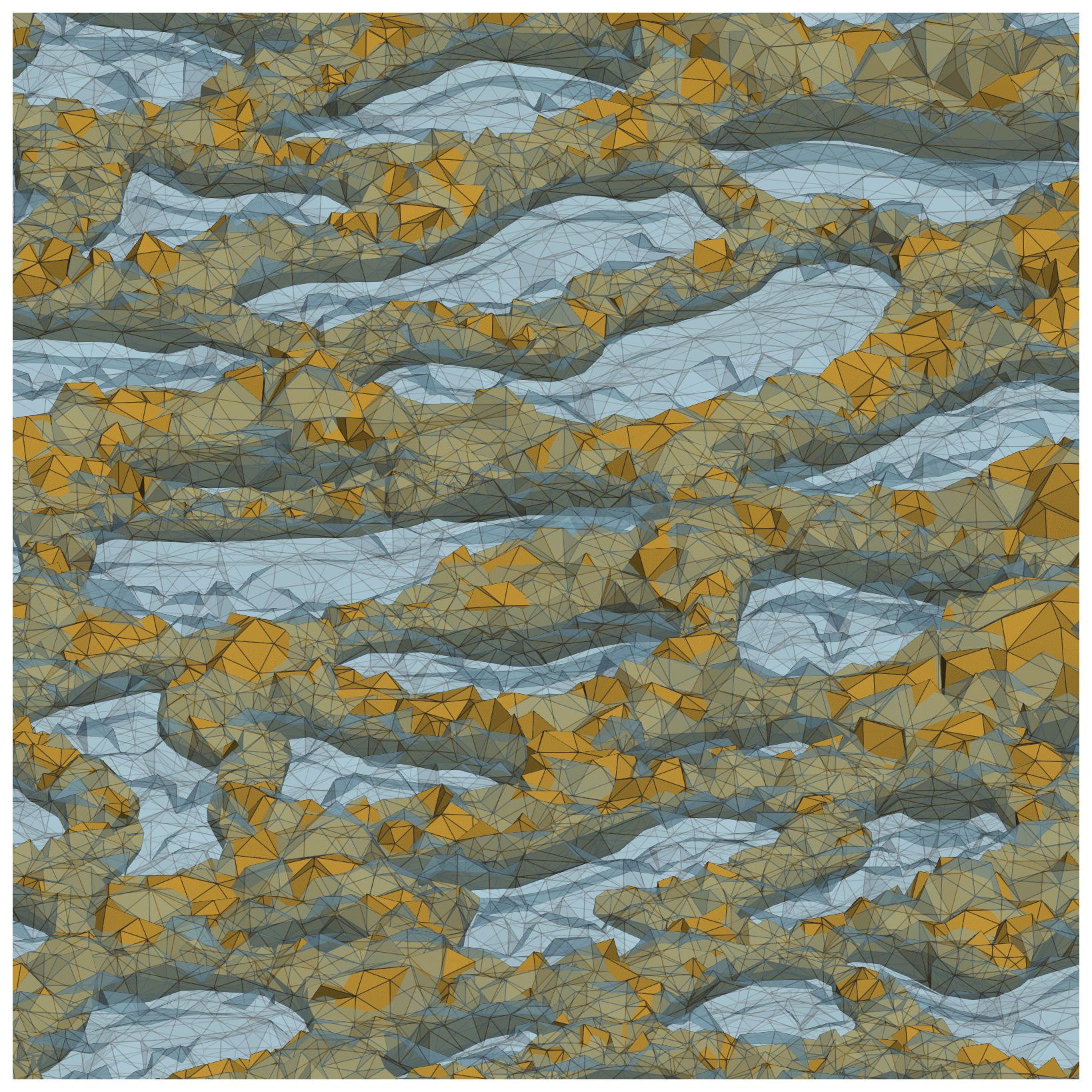}
\caption{}
\end{subfigure}
\caption{(Color online) Chick embryo yolk sac repair and two-solid mesh. (a) Raw vascular surface in gray with the boundary edges around holes marked in orange. The inset is a local enlargement of the raw vascular surface showing the boundary edges of a hole. (b) Repaired vascular surface in blue from the same camera, which closes to a watertight surface while the fine vessel structure is retained. (c) The two solid meshes nested in the same mid-plane section, with the vascular solid in gold inside the translucent enclosing solid in pale blue, and (d) a close-up of the nested meshes with the element edges drawn.}
\label{fig:egg_biological_shells}
\end{figure}

After decimation, the vascular solid and the enclosing solid are meshed independently. \Cref{fig:egg_biological_shells}(a) shows the raw vascular surface, with the boundary edges around its holes marked in orange. The inset in panel (a) provides a local enlargement of a surface hole and its boundary edges. \Cref{fig:egg_biological_shells}(b) shows the repaired vascular surface. \Cref{fig:egg_biological_shells}(c) shows the two meshed solids nested in a mid-plane section, and \cref{fig:egg_biological_shells}(d) shows a close-up near the rim.

The framework finally created a single conformal two-region assembly, in which the vascular region and the surrounding mesoderm are meshed together across a shared interface. The vascular solid is nested inside the enclosing solid with zero colliding triangle pairs.

\begin{table}[pos=htbp]
\centering
\footnotesize
\setlength{\tabcolsep}{4pt}
\renewcommand{\arraystretch}{0.92}
\caption{Chick embryo yolk sac two-solid results.}
\label{tab:egg_yolk}
\begin{tabularx}{\linewidth}{@{}Xrr@{}}
\toprule
Audited quantity & Vasculature & Mesoderm \\
\midrule
\multicolumn{3}{@{}l}{\emph{Repaired surface (full density)}} \\
Raw boundary edges / loops & $3{,}065$ / $658$ & $3{,}961$ / $885$ \\
Raw components / non-manifold edges & $9$ / $4$ & $1$ / $0$ \\
Repaired faces & $3{,}420{,}202$ & $4{,}197{,}974$ \\
Watertight / boundary edges / non-manifold edges & yes / $0$ / $0$ & yes / $0$ / $0$ \\
Self-intersections (PyMeshLab/PyMeshFix/MeshLib) & $0$ / $0$ / $0$ & $0$ / $0$ / $0$ \\
Surface-area ratio (repaired over raw) & $1.005$ & $1.004$ \\
Face-count ratio (repaired over raw) & $1.001$ & $1.000$ \\
Minimum per-axis extent ratio (thin-feature check) & $0.99996$ & $0.99997$ \\
Hausdorff distance over bounding-box diagonal & $0.015396$ & $0.017133$ \\
\midrule
\multicolumn{3}{@{}l}{\emph{Bounded-error decimation for meshing}} \\
Decimated faces & $383{,}440$ & $403{,}376$ \\
Hausdorff distance to the repaired surface, over bounding-box diagonal & $0.00020$ & $0.00021$ \\
Decimated over repaired area ratio / Decimated over repaired minimum extent ratio & $1.003$ / $1.000$ & $1.000$ / $0.997$ \\
\bottomrule
\end{tabularx}
\end{table}

\section{Targeted Defeaturing}
\label{sec:case_studies}

In this section, we test \agentname on targeted defeaturing and meshing of the defeatured geometry. The request identifies features that have to be removed and everything else has to stay. Unlike repair, which must preserve the object while removing defects, targeted defeaturing requires the framework to recognize what each piece of the geometry is before it determines if it is a feature named in the request, or protected geometry. This decision cannot be made from size or connectivity alone. A feature targeted for removal is often as small and as loosely attached as a feature that has to stay, so a size-based filter will not work. %

\subsection{Selection of Candidate Features}
\label{sec:feature_selection}

The selection of candidate features for removal is carried out by a script written for the current input and approved by the reviewer. %
The script first turns the input into a graph. %
The nodes of the graph are the geometric entities of the input, from vertices, edges, and faces up to connected components, boundary loops, non-manifold entities, and local surface patches, whichever the source representation provides. The edges of the graph record which entities share a boundary, lie next to each other, or belong to the same component. Nodes and edges carry attributes. The attributes can be geometric or semantic. Geometric attributes include area, curvature, normal orientation, boundary status, component size, and distance to the neighboring patches. Semantic attributes include a defect likelihood and whether the entity may be a letter or symbol named in the user request. Where these entities come from depends on the input format. For a STEP file, Open CASCADE provides the faces, edges, and vertices of the boundary representation and their incidence relations, and later also executes the healing and defeaturing operations, while FreeCAD only imports, inspects, and exports the CAD data. For an STL or OBJ file, the script builds the face adjacency from the shared mesh edges and finds the connected face groups by walking along it.

The script then walks through the graph to find the regions that the request may refer to. The graph is traversed using breadth-first and depth-first searches. The breadth-first search starts from an entity and moves outwards in all directions at once to gather the connected pieces of a defective region and keep a removal from spreading into unrelated components. The depth-first search moves along one chain of neighbors at a time, which is a depth-first search, follows a thin feature to its end, for example, the strokes of an engraved letter or a thin branch of a surface. %
On top of the walks, the script checks for known patterns, such as an isolated patch, a repeated letter-like depression, a small disconnected component, or a non-manifold neighborhood. The outcome is a set of candidate regions, built by rules such as grouping adjacent small faces, collecting the faces around a boundary, ranking the disconnected components by area, or picking the patches inside a region that the request points to. Each candidate is described by a record of its size, its connectivity, its location, and its local geometry. The agent receives the user request, the candidate records, and rendered silhouettes of the candidates, but not the geometry itself, and proposes one of the allowed operations. The script then carries out the change, and the deterministic validators of \cref{sec:metrics} decide whether the result is accepted.

\subsection{Game Controller}
\label{sec:snes_controller}
\label{sec:results_defeaturing}

\begin{figure}[pos=htbp]
\centering
\setlength{\panelh}{0.34\linewidth}\setlength{\panelhb}{0.215\linewidth}
\begin{subfigure}[t]{0.586\linewidth}
\centering
\includegraphics[height=\panelh]{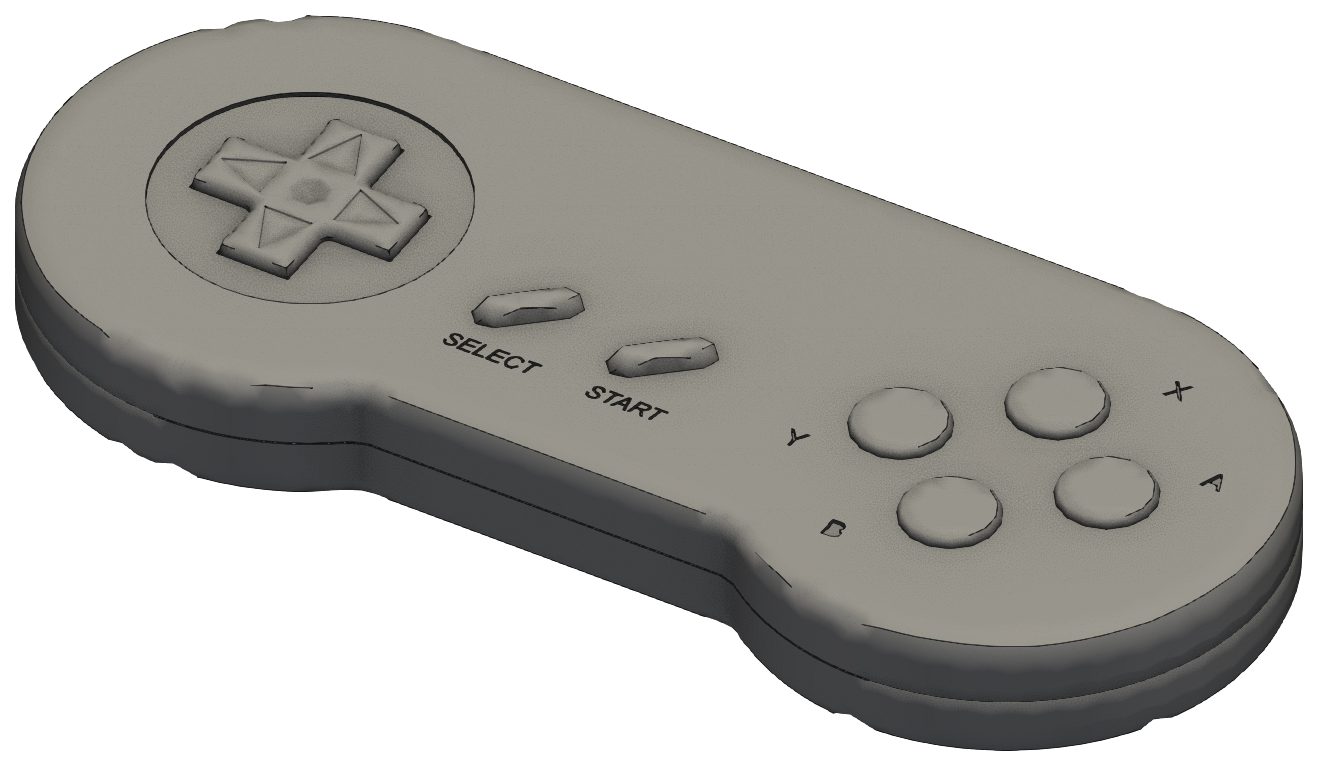}
\caption{}
\end{subfigure}\hspace{0.03\linewidth}%
\begin{subfigure}[t]{0.34\linewidth}
\centering
\includegraphics[height=\panelh]{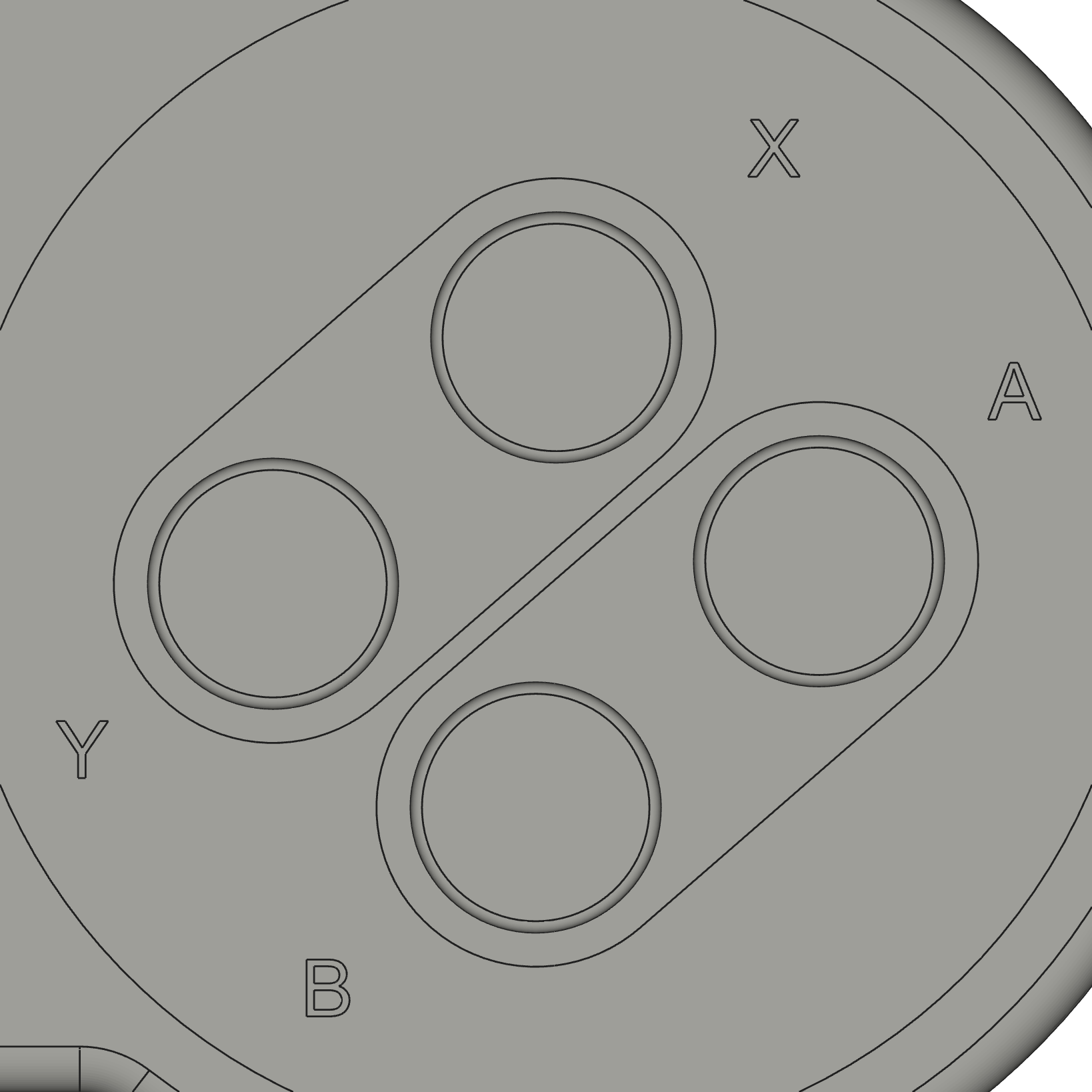}
\caption{}
\end{subfigure}

\vspace{0.3em}
\begin{subfigure}[t]{0.215\linewidth}
\centering
\includegraphics[height=\panelhb]{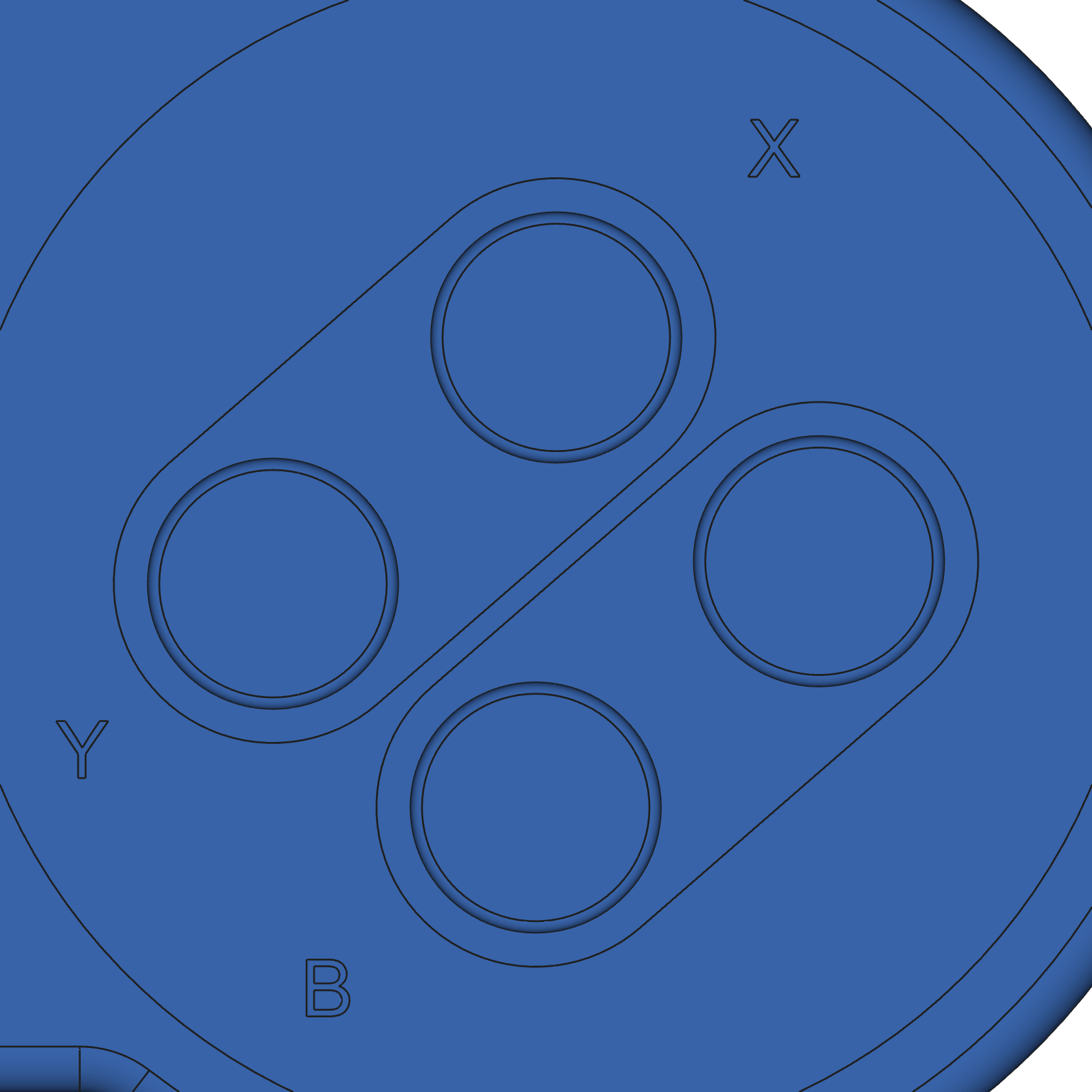}
\caption{}
\end{subfigure}\hspace{0.015\linewidth}%
\begin{subfigure}[t]{0.215\linewidth}
\centering
\includegraphics[height=\panelhb]{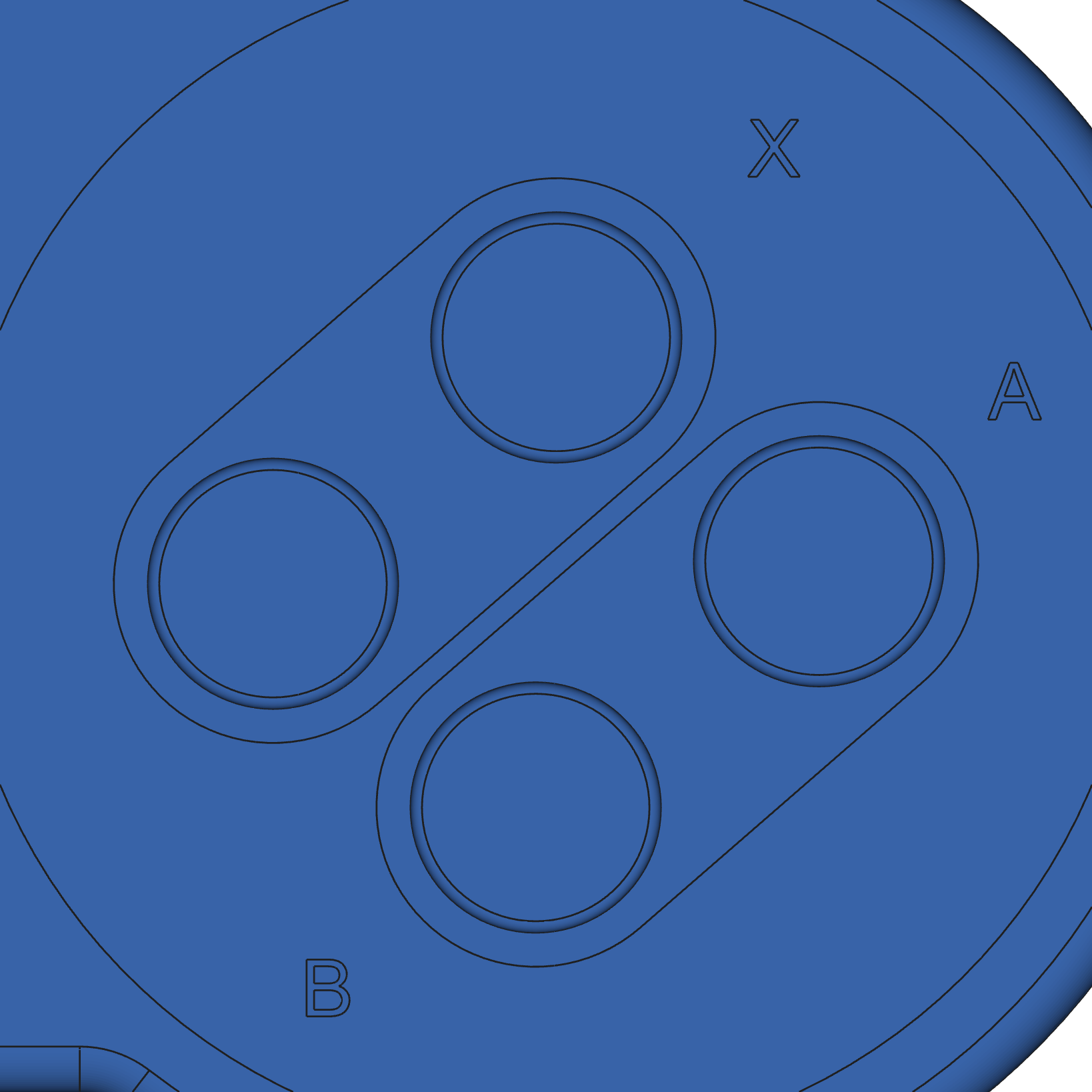}
\caption{}
\end{subfigure}\hspace{0.015\linewidth}%
\begin{subfigure}[t]{0.215\linewidth}
\centering
\includegraphics[height=\panelhb]{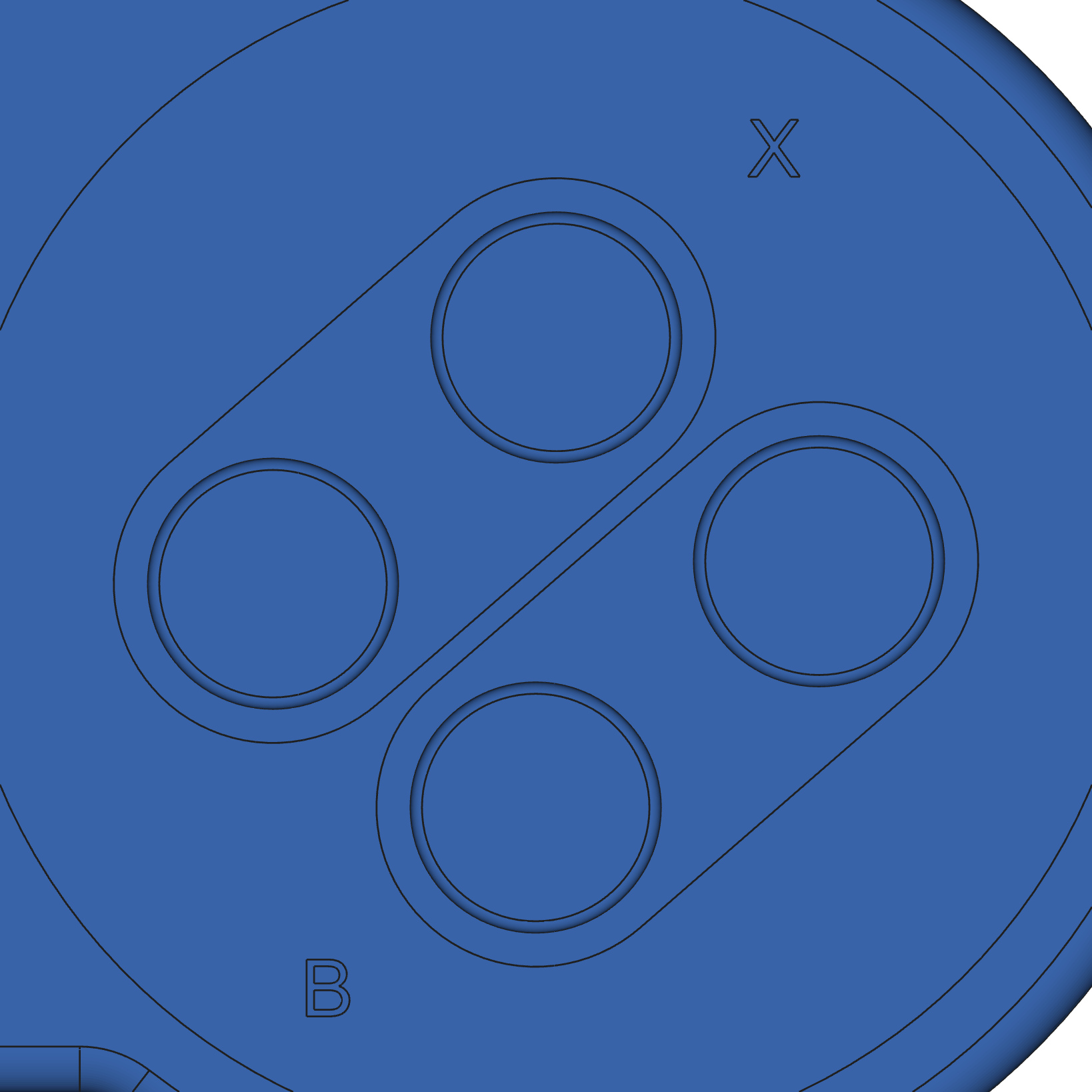}
\caption{}
\end{subfigure}\hspace{0.015\linewidth}%
\begin{subfigure}[t]{0.283\linewidth}
\centering
\includegraphics[height=\panelhb]{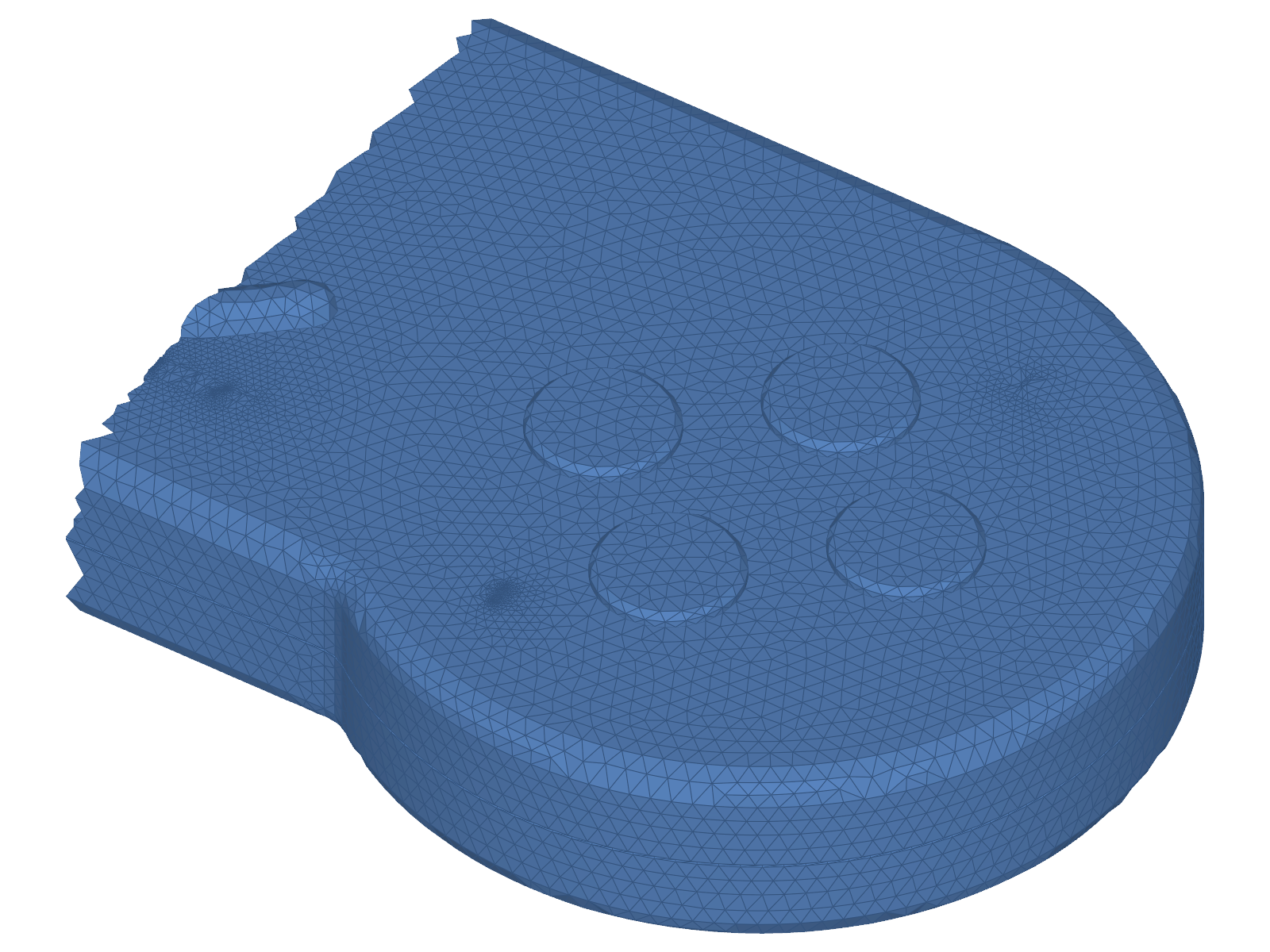}
\caption{}
\end{subfigure}
\caption{(Color online) SNES controller defeaturing for the three natural-language requests. (a) The complete input controller in grey with all engraved features, namely, the directional pad, the \textsc{select} and \textsc{start} labels, and the X, A, Y, and B labels. (b) The button panel of the input with the X, A, Y, and B labels present, in grey. (c)--(e) Generated outputs in blue after the requested removal of all A letters, of the Y letter, and of the A and Y letters on the button panel, respectively. Panels (b)--(e) are rendered from the same top-down camera with the engraved edges drawn in black. In each case, the non-targeted labels, the buttons, and the panel outline are preserved. (f) The surface triangulation of the accepted A+Y output, clipped across the button panel, with the element edges drawn. The three outputs correspond to the mesh statistics in \cref{tab:snes_defeature}.}
\label{fig:snes_defeature}
\end{figure}

This case tests feature removal constrained by location. We select a Super Nintendo Entertainment System (SNES) controller [see \cref{fig:snes_defeature}(a)] from the Cad Crowd model by AdamRMonson~\cite{adamrmonson2023snes} because its shallow labels sit next to button cavities and panel edges of the same size, which have to stay; see \cref{fig:snes_defeature}(b). Three natural-language requests of increasing selectivity are tested: (1) remove all A letters present in the geometry; (2) remove the Y letter present in the geometry; (3) remove only the A and Y letters on the button panel.

The first request removes both the A on the button panel and the A in \textsc{start}. The second request removes the Y. The third request is the most selective, since the same letter has to be told apart by its location on the controller. It removes the panel A and Y while preserving the A in \textsc{start}. The agent identifies the letters from cross-sections of the input solids, together with their sizes and positions. The letters are represented as thin inserts seated in the surrounding parts. Deleting an insert would leave its letter-shaped pocket. The generated script therefore joins each selected insert to its supporting solid and removes the internal boundaries. For the third request, only the A and Y on the button panel are selected. The validation checks confirm the disappearance of their outlines and the preservation of the non-targeted labels, button cavities, and remaining parts.

\Cref{fig:snes_defeature}(b)--(e) show the button panel before and after each of the three removals. \Cref{fig:snes_defeature}(a) and (f) show the full controller and the surface triangulation of the A+Y output. In every case, the surrounding panel is preserved, with a relative change in the controller's volume below $3.5\times10^{-7}$ and a surface-area ratio $\rho_A$ that differs from one by less than $5.7\times10^{-4}$.

\Cref{tab:snes_defeature} reports the tetrahedral meshes generated by repeating all three requests from the original STEP input, with the requirement that every tetrahedron satisfy $q_{\mathrm{MR}}>0.05$. The framework repairs short CAD edges before tetrahedralization and optimizes the meshes with Gmsh. All retained solids are meshed, with minimum $q_{\mathrm{MR}}$ values between $0.0651$ and $0.0755$ and mean values between $0.792$ and $0.806$. None contains inverted tetrahedra. 

\begin{table}[pos=htbp]
\centering
\footnotesize
\setlength{\tabcolsep}{4pt}
\renewcommand{\arraystretch}{0.92}
\caption{SNES controller defeaturing: tetrahedral mesh produced for each natural-language request. The absolute relative change in CAD volume is measured with respect to the input CAD, and $V$ denotes its volume. Here, $\rho_A$ is the ratio of the surface area of the output to that of the input CAD. Mesh quality is measured by $q_{\mathrm{MR}}$.}

\label{tab:snes_defeature}
\begin{tabularx}{\linewidth}{@{}Xrrrrr@{}}
\toprule
Request & $N_t$ & Min $q_{\mathrm{MR}}$ & Mean $q_{\mathrm{MR}}$ & $\Delta V/V$ & $\rho_A$ \\
\midrule
Remove all ``A'' letters & 176{,}032 & 0.075546 & 0.806 & $3.5\times10^{-7}$ & $0.99943$ \\
Remove the ``Y'' & 822{,}538 & 0.065095 & 0.799 & $3.2\times10^{-7}$ & $0.99978$ \\
Remove ``A''+``Y'' on button panel & 168{,}837 & 0.073210 & 0.792 & $2.4\times10^{-7}$ & $0.99950$ \\
\bottomrule
\end{tabularx}
\end{table}

\subsection{Control Plate}
\label{sec:printer_plate}

\begin{figure}[pos=htbp]
\centering
\begin{subfigure}[t]{0.23\linewidth}
\centering
\begin{tikzpicture}
\node[anchor=south west,inner sep=0] (panel) at (0,0)
  {\includegraphics[width=\linewidth]{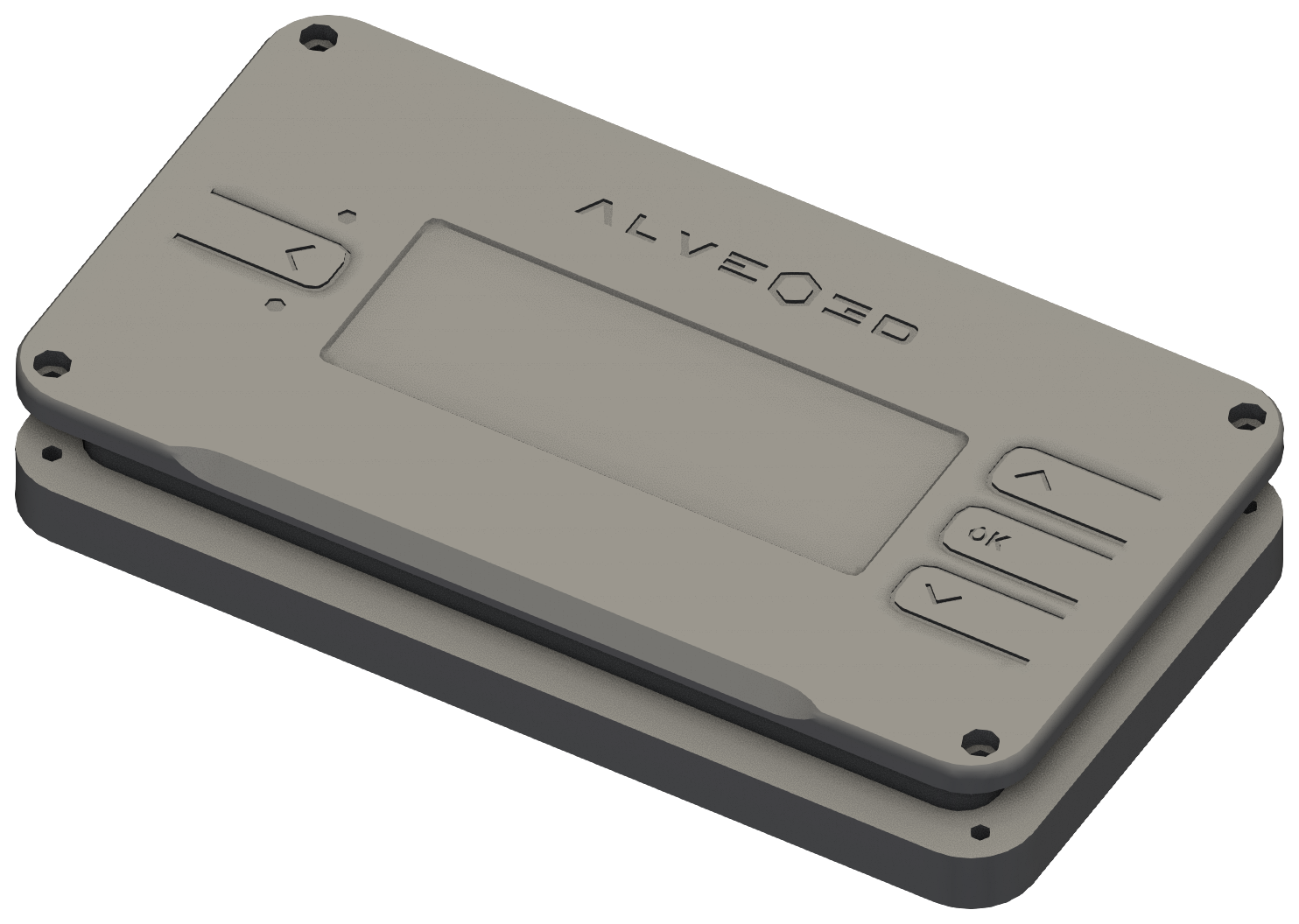}};
\begin{scope}[x={(panel.south east)},y={(panel.north west)}]
\draw[floworange,line width=0.8pt] (0.795,0.482) ellipse[x radius=0.039,y radius=0.040];
\end{scope}
\end{tikzpicture}
\caption{}
\end{subfigure}\hspace{0.015\linewidth}%
\begin{subfigure}[t]{0.23\linewidth}
\centering
\includegraphics[width=\linewidth]{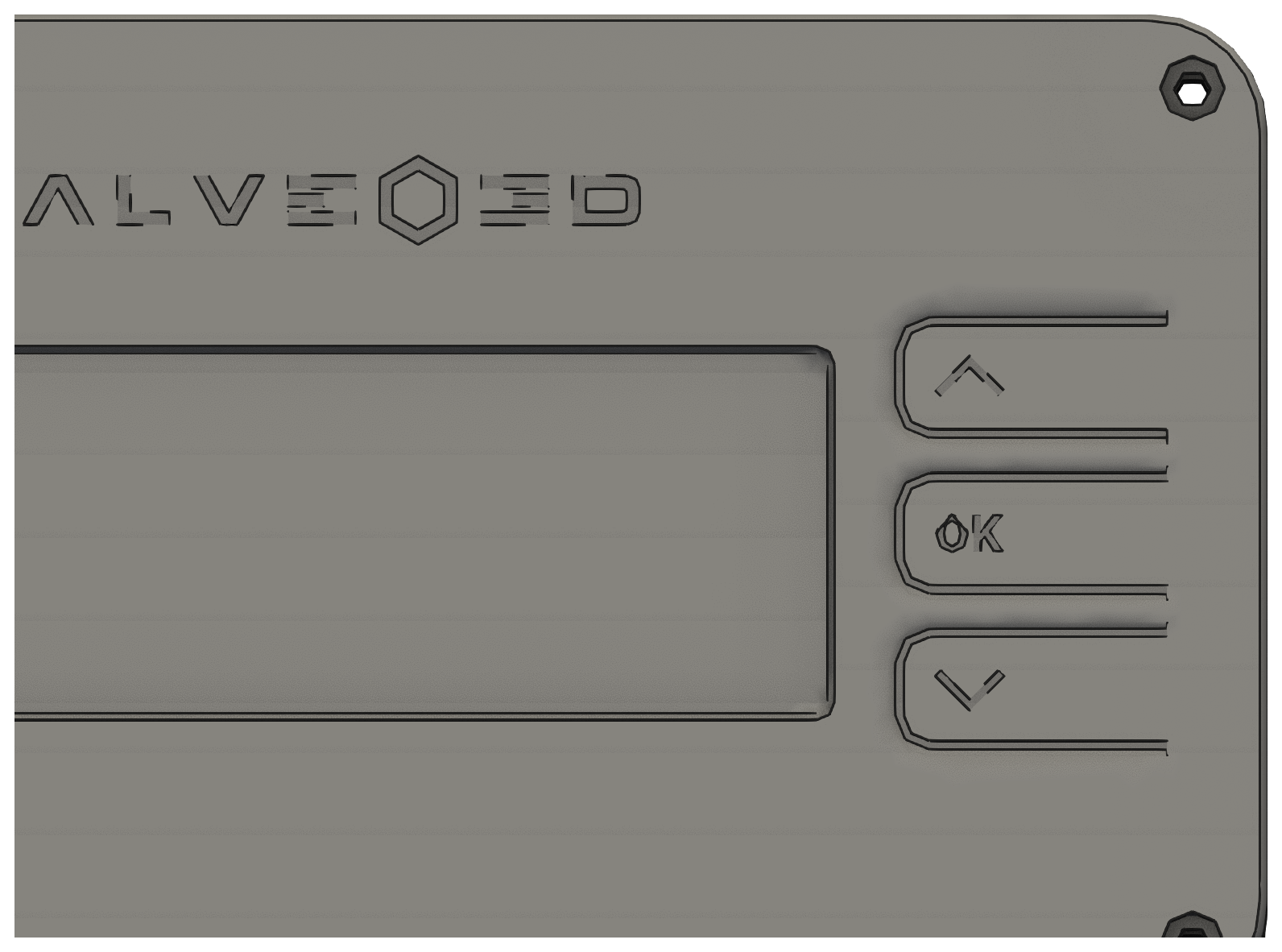}
\caption{}
\end{subfigure}\hspace{0.015\linewidth}%
\begin{subfigure}[t]{0.23\linewidth}
\centering
\begin{tikzpicture}
\node[anchor=south west,inner sep=0] (panel) at (0,0)
  {\includegraphics[width=\linewidth]{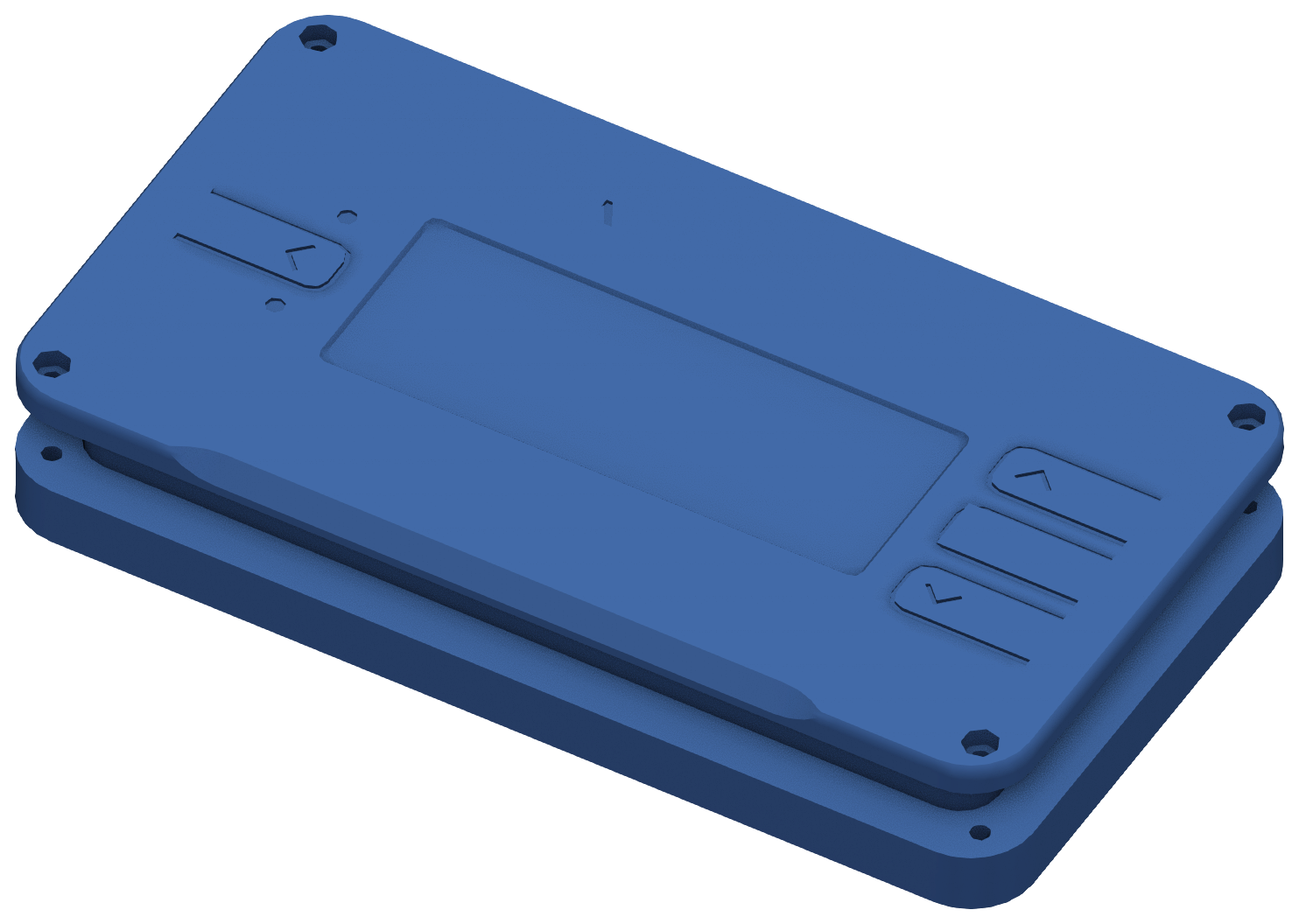}};
\begin{scope}[x={(panel.south east)},y={(panel.north west)}]
\draw[floworange,line width=0.8pt] (0.795,0.482) ellipse[x radius=0.039,y radius=0.040];
\end{scope}
\end{tikzpicture}
\caption{}
\end{subfigure}\hspace{0.015\linewidth}%
\begin{subfigure}[t]{0.23\linewidth}
\centering
\includegraphics[width=\linewidth]{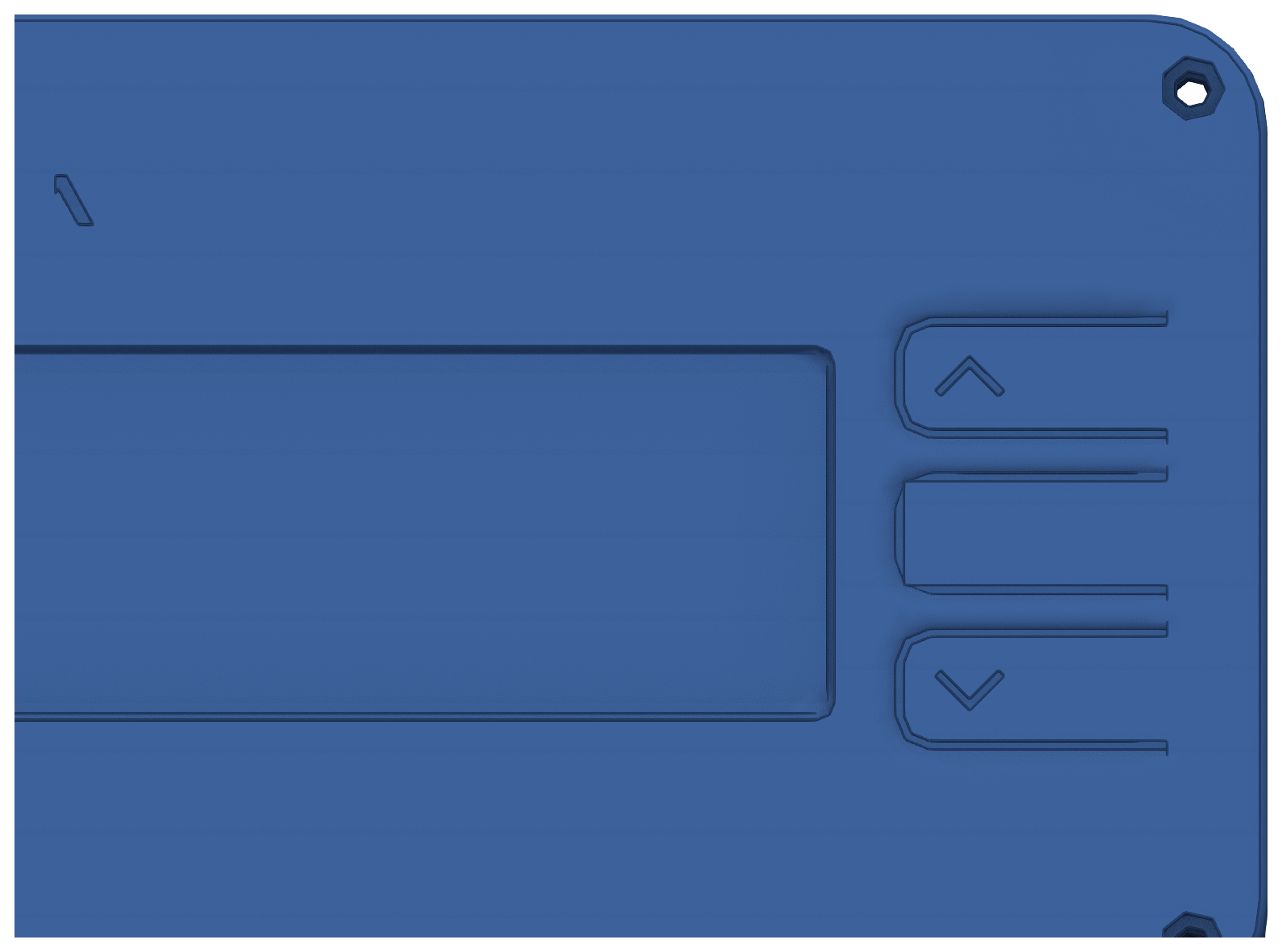}
\caption{}
\end{subfigure}
\caption{(Color online) Control-plate engraved-text removal under a preservation constraint. (a) The raw plate in grey and (c) the output in blue from the same camera. The orange ellipse in (a) and (c) marks the A-like up arrow. (b), (d) Close-ups of the text region before and after the removal, respectively.}
\label{fig:plate_defeature}
\end{figure}

Here, we use Foxbiker's Anet A8 display-panel model~\cite{foxbiker2018aneta8} to test engraved-text removal under a preservation constraint; see \cref{fig:plate_defeature}. The request is to remove the engraved letters without removing other symbols. The plate contains many shallow repeated depressions, but not all of them are text. For example, there is a directional symbol at the top, marked in \cref{fig:plate_defeature} (orange circle), that represents an arrow, but is very similar to an A. The script scores the candidate text strokes by shape, local neighborhood, and agreement with the request, and the LLM separates the brand text from the ambiguous symbols. The selected operation targets the engraved brand text and the \textsc{ok} label and preserves the arrow-like symbols and the corner holes, as shown in \cref{fig:plate_defeature}(c)--(d). The audit of the output flags 16 faces as possible remnants of the engraved text, including faces of the ambiguous regions that are retained for review. These flags refer to individual faces, not to letters, and they do not establish whether readable text remains. Therefore, the complete removal of the requested text was not confirmed by the agent, but visual inspection indicates that the output is correct. The defeatured plate is meshed into $120{,}836$ tetrahedra with no inverted elements, a mean $q_{\mathrm{MR}}$ of $0.832$, and a minimum $q_{\mathrm{MR}}$ of $0.126$. Therefore, all elements satisfy the requirement $q_{\mathrm{MR}}>0.05$.

\subsection{Spine Implant}
\label{sec:spine_implant}

\begin{figure}[pos=htbp]
\centering
\setlength{\panelh}{0.30\linewidth}
\begin{subfigure}[t]{0.18\linewidth}
\centering
\includegraphics[height=\panelh]{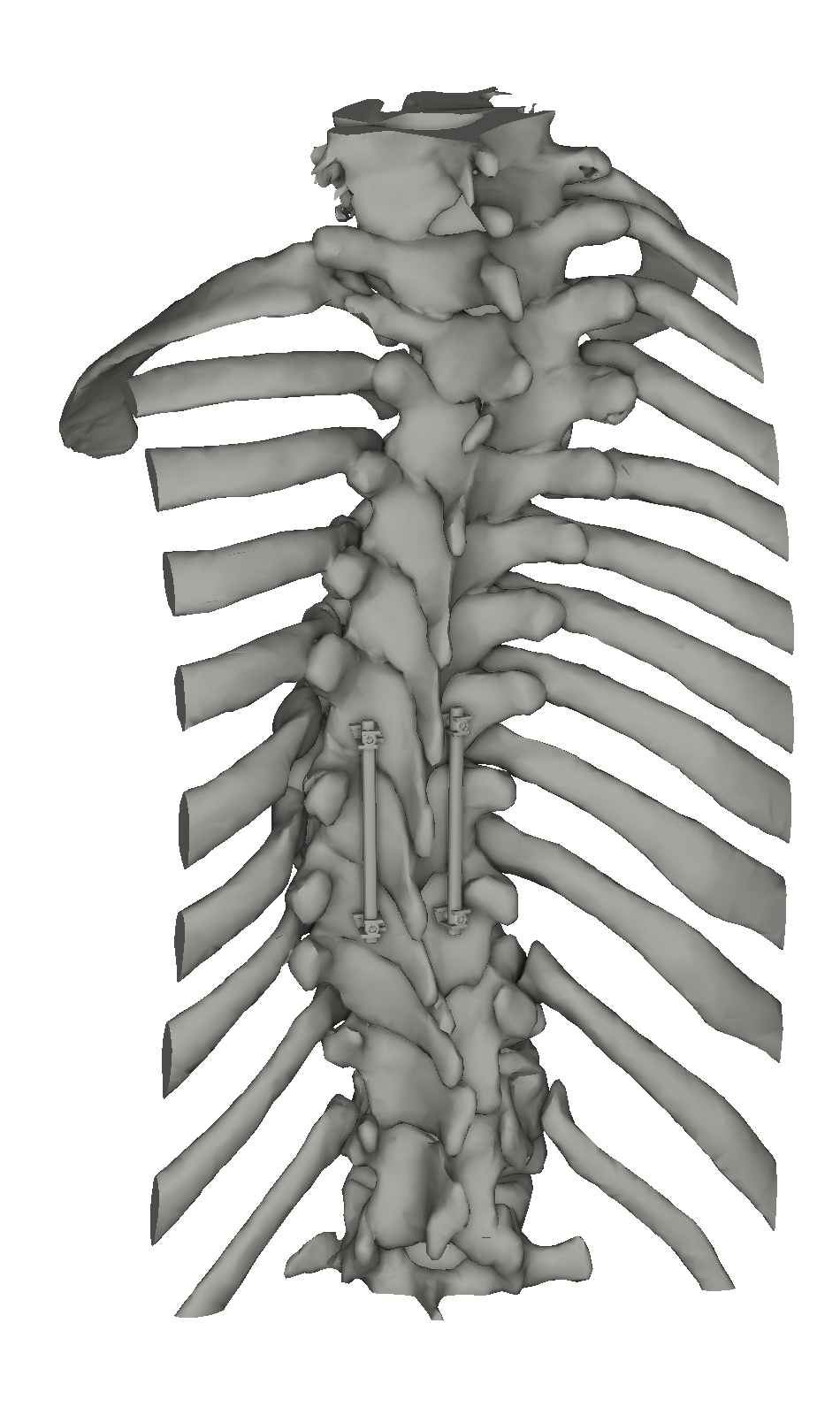}
\caption{}
\end{subfigure}\hspace{0.01\linewidth}%
\begin{subfigure}[t]{0.3\linewidth}
\centering
\includegraphics[height=\panelh]{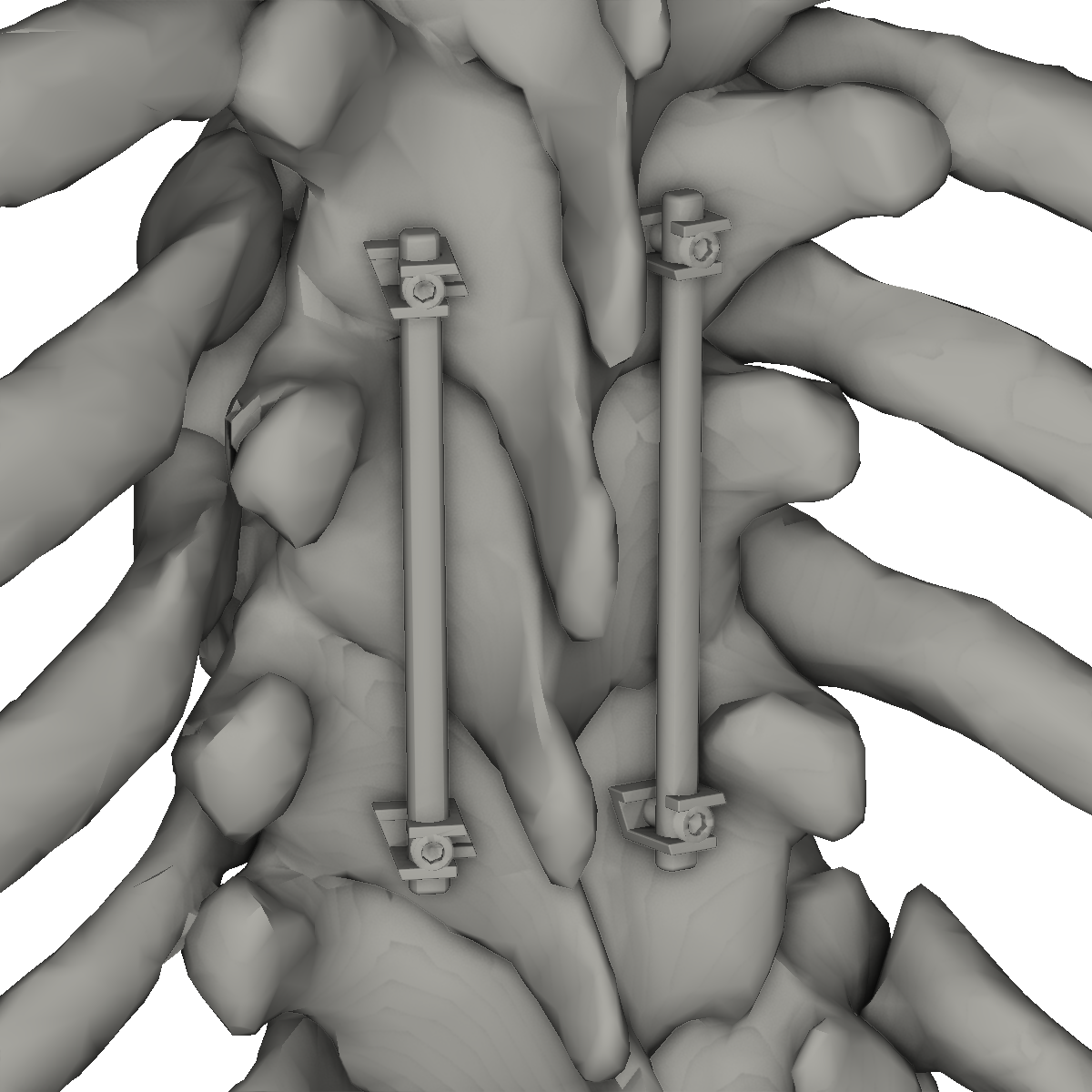}
\caption{}
\end{subfigure}\hspace{0.01\linewidth}%
\begin{subfigure}[t]{0.18\linewidth}
\centering
\includegraphics[height=\panelh]{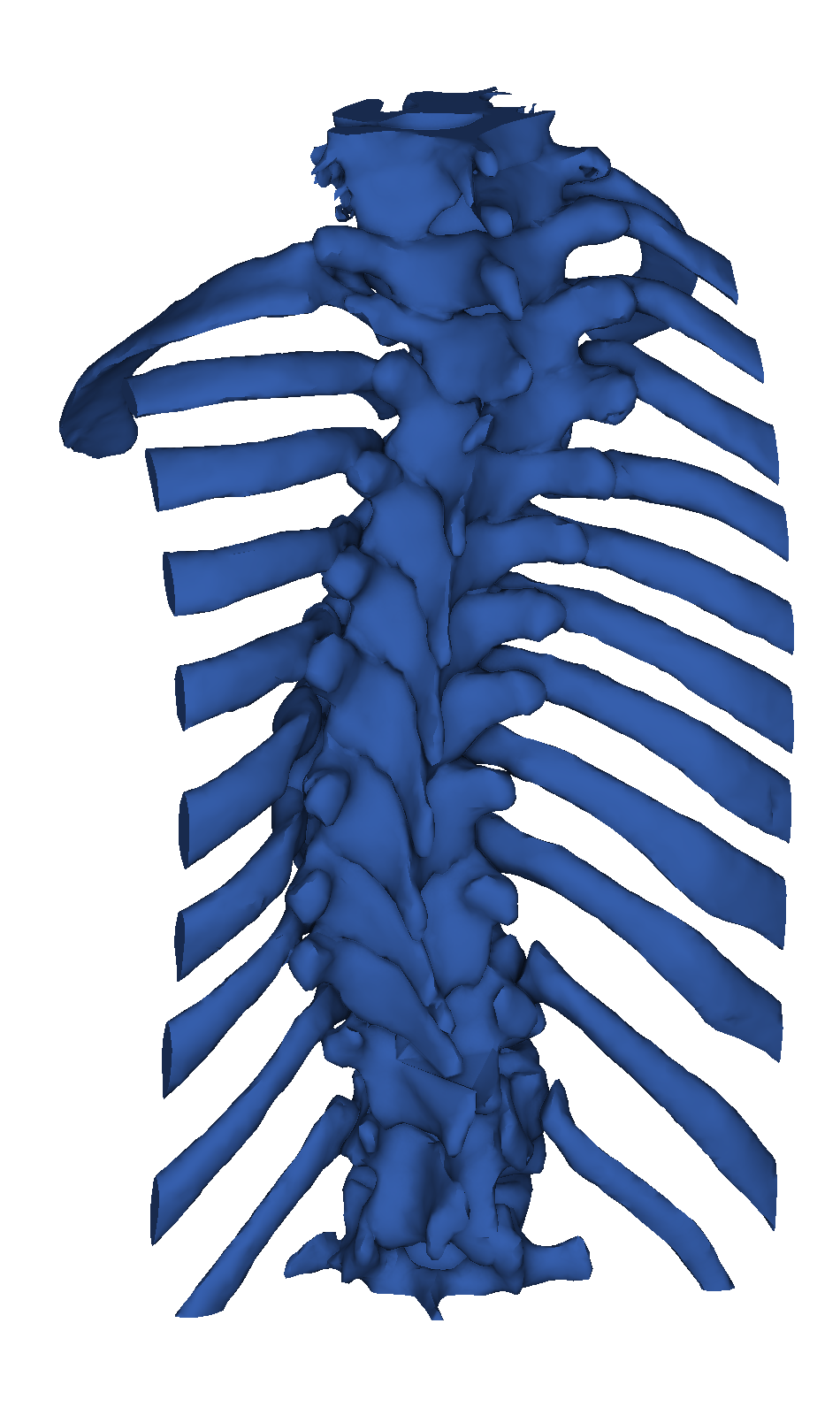}
\caption{}
\end{subfigure}\hspace{0.01\linewidth}%
\begin{subfigure}[t]{0.3\linewidth}
\centering
\includegraphics[height=\panelh]{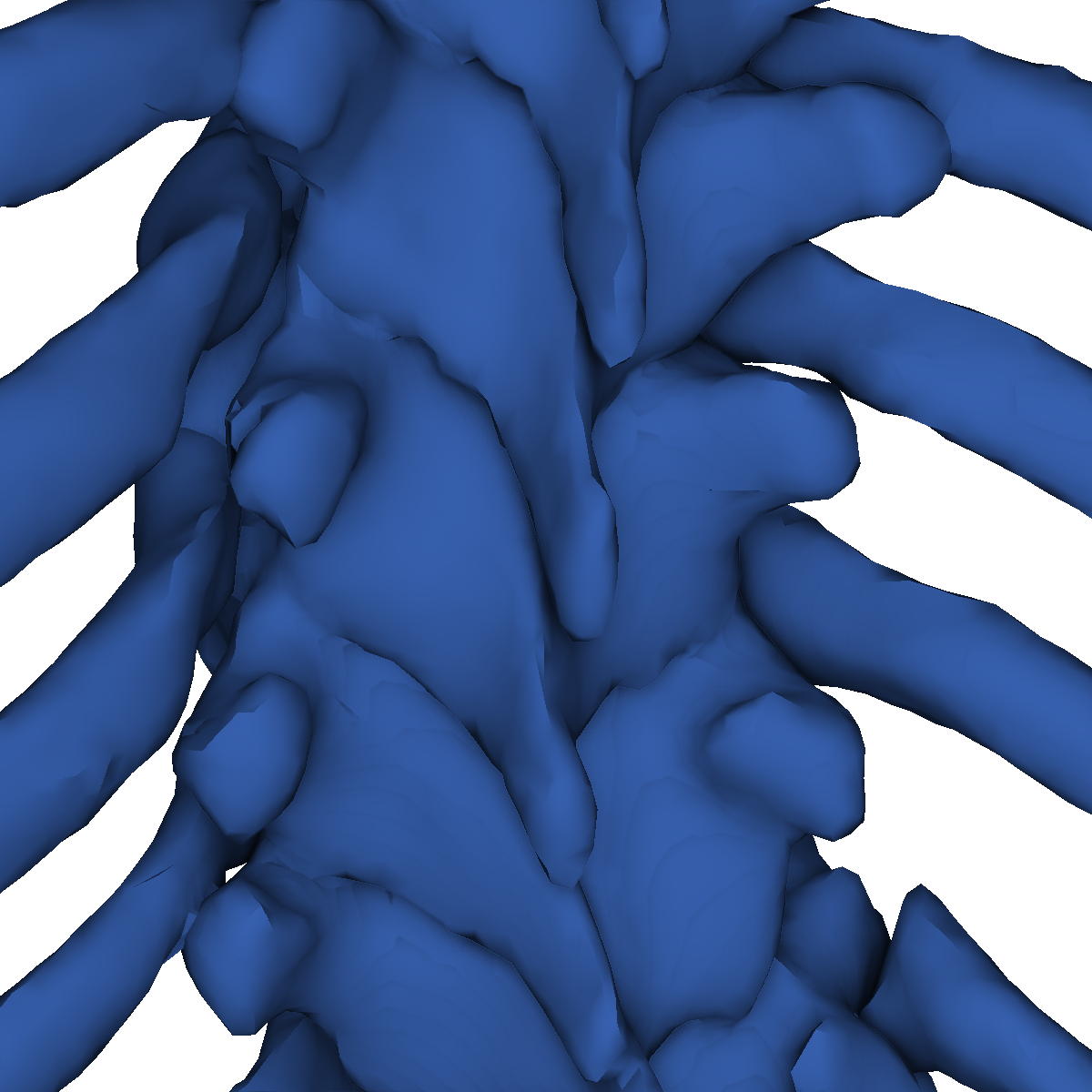}
\caption{}
\end{subfigure}
\caption{(Color online) Spine implant removal from the same posterior hardware-side view. (a) Raw input surface in grey with the screws and rods. (c) Repaired geometry of the accepted run in blue from the same camera. (b), (d) Close-ups of the geometry before and after the removal, respectively.}
\label{fig:spine_implant_repair}
\end{figure}

Here, the input is the geometry of a human spine with an implant [see Figs.~\ref{fig:spine_implant_repair}(a)--(b)] and the natural-language request is to eliminate the implant, heal the surface, make the result watertight, and generate a mesh with $q_{\mathrm{MR}}>0.05$ for every tetrahedron. First, \agentname identifies the connected components corresponding to the implant and removes them. Then, it repairs the remaining geometry by welding vertices and applying PyMeshFix~\cite{attene2010meshfix}. Finally, the agent retriangulates the surface with PyMeshLab, adjusts it locally near poorly shaped elements with MeshLib, and uses Gmsh to generate and optimize the tetrahedral mesh. The surface changes are checked against the retained anatomy before the mesh is accepted.

The request specifies $22$ removal targets, each given as a center and a radius, which the framework matches to connected components of the original STL. Out of the 22 targets, $16$ are compact neighborhoods centered on the screws and hardware pieces, and $6$ are overlapping neighborhoods that cover the lower, middle, and upper portions of each of the two elongated rods. These neighborhoods guide the selection of the hardware components. All $18$ hardware components are removed, while the bone component is retained for repair and meshing. To assess the surface outside the targets, we measure the distance from each vertex outside the $22$ target spheres to the nearest triangle of the other surface, from the input to the boundary of the volume mesh and vice versa. The 95th percentiles are $0.0737$\% and $0.000017$\% of the bounding-box diagonal of the input, respectively, while the maximum vertex distances are $1.24$\% and $1.45$\%. The repaired geometry closes to a single surface and encloses a single connected volume, which is meshed into $184{,}009$ tetrahedra.

\begin{figure}[pos=!htb]
\centering
\setlength{\panelh}{0.42\linewidth}\setlength{\panelhb}{0.378\linewidth}
\begin{subfigure}[t]{0.46\linewidth}
\centering
\includegraphics[height=\panelhb]{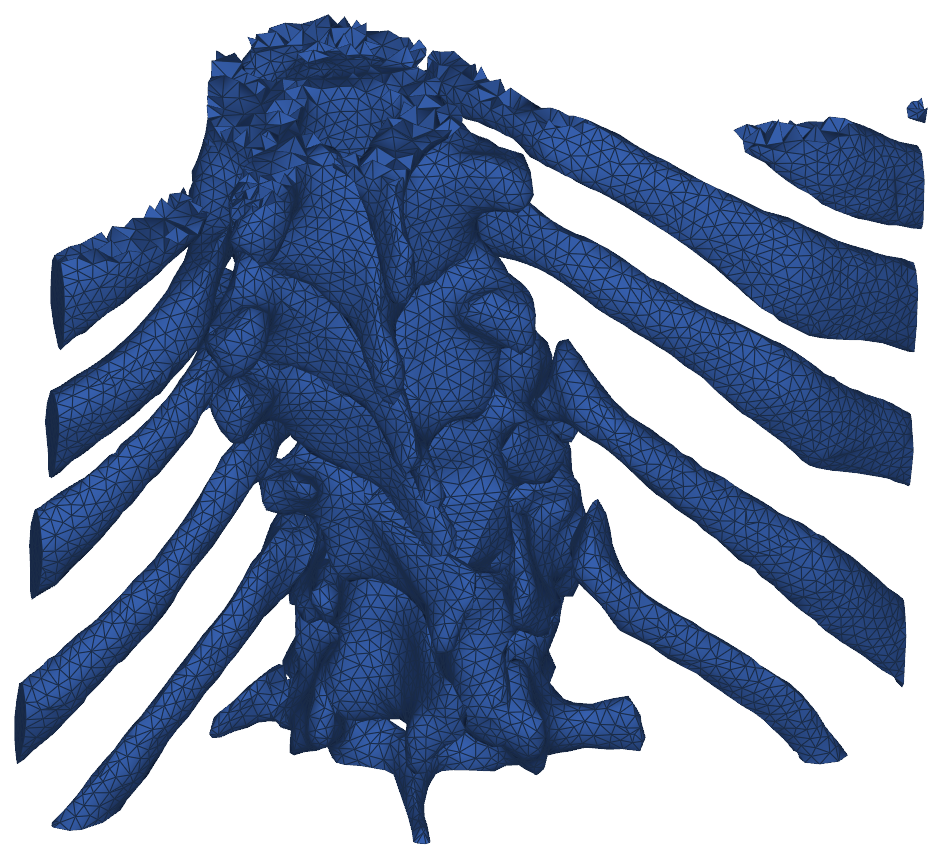}
\caption{}
\end{subfigure}\hspace{0.04\linewidth}\begin{subfigure}[t]{0.46\linewidth}
\centering
\includegraphics[width=\linewidth,height=\panelhb,keepaspectratio]{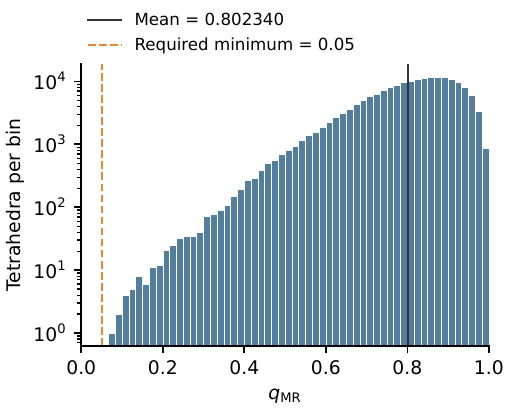}
\caption{}
\end{subfigure}
\caption{(Color online) Accepted spine implant mesh ($N_t = 184{,}009$, zero inverted elements). (a) Lower half of the mesh, with element edges drawn and interior tetrahedra exposed. (b) Distribution of $q_{\mathrm{MR}}$ over all $184{,}009$ tetrahedra, using 60 bins on $[0,1]$. The mean is $0.802340$, and every element has $q_{\mathrm{MR}}>0.05$.}
\label{fig:spine_implant_mesh_quality}
\end{figure}

\Cref{fig:spine_implant_repair} shows the raw input with the rods and screws [panels (a) and (b)] and the repaired geometry of the accepted run [panels (c) and (d)]. The inputs and outputs are rendered from the same camera so that they can be compared. The corresponding mesh cut and $q_{\mathrm{MR}}$ distribution are shown in \cref{fig:spine_implant_mesh_quality}. The mesh has a minimum $q_{\mathrm{MR}}$ of $0.081242$ and a mean of $0.802340$. Thus, all $184{,}009$ elements satisfy the requested threshold of $0.05$.

\section{Assembly of Segmented Parts}
\label{sec:assembly}

In this section, we test \agentname on an input that consists of several separately segmented parts which have to become one simulation domain. Here the framework has to decide how the parts relate to one another, whether they overlap, touch, or contain one another, whether a fragmented part can be closed without losing its extent, and how the contacts between them are resolved. These decisions are critical because a meshable domain does not exist until the parts are joined.

\begin{figure}[pos=htbp]
\centering
\includegraphics[width=\linewidth]{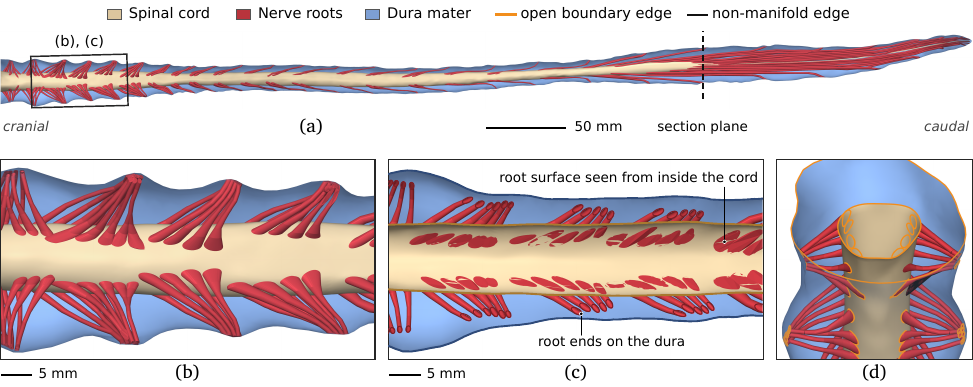}
\caption{(Color online) Input surfaces of the spinal fluid case, with the spinal cord in beige, the nerve roots in red, and the dura in blue. (a) The complete assembly. The box marks the segment shown in (b) and (c), and the dashed line marks the transverse section plane. (b) Close-up of the boxed segment. (c) The same segment cut by a longitudinal plane, which shows root surfaces inside the cord and root ends on the dura. (d) End view of the input surfaces, with the open boundary edges in orange and the non-manifold edges in black.}
\label{fig:fsi_anatomy}
\end{figure}

The input to the framework consists of three different surfaces: The spinal cord, the dura mater, and the nerve roots. The spinal cord is the central column of nervous tissue. It is surrounded by the dura mater, a protective membrane that forms a sheath around the cord, and the space between the two is filled with cerebrospinal fluid (CSF). The nerve roots are slender branches that extend from the cord, cross the CSF, and exit through the dura. The domain that needs to be meshed is the CSF between the cord and the dura, excluding the interiors of the nerve roots. \Cref{fig:fsi_anatomy} shows the three surfaces in the complete assembly, in an enlarged segment, in a longitudinal cut of that segment, and in an end view. The three surfaces come from the subject-specific model of Sass et al.~\cite{sass2017spinalModel}, which was also used in the mixed-dimensional fluid--structure interaction (FSI) study of Putluru et al.~\cite{putluru2025mixedFsi}. The natural-language request states that the nerves are located between the dura and the cord, with the dura as the outer layer and the cord as the inner layer. It asks the framework to repair the geometry, ensure watertightness, generate the combined geometry, and create a valid mesh of the fluid rather than the surrounding tissues.

The main difficulty of this case is the collision between the nerve roots and the walls. The raw nerve roots penetrate and touch the cord and the dura, so the fluid domain cannot be meshed until the nerve geometry is made consistent with the walls. The framework resolves the collision by making the nerve surface an interior boundary of the fluid domain. First, it cleans each of the three surfaces on its own, closes the construction solids, and reconstructs the fragmented root surfaces. Then, it assembles the cord and the dura into the CSF domain and repairs it into a topology-clean surface without self-intersections. A deterministic audit checks the contacts between the repaired surfaces before subtraction. The framework then subtracts the nerve volume from the CSF volume with a robust boolean, which returns a watertight difference  with zero holes and zero self-colliding triangles, so that the nerve roots define internal walls of the fluid domain. Small disconnected pockets are removed, leaving one connected fluid compartment. After the boolean, the same audit checks the fluid boundary for closure, manifold connectivity, and self-intersections; see \cref{tab:spine_conformal}.

\begin{figure}[pos=htbp]
\centering
\includegraphics[width=\linewidth]{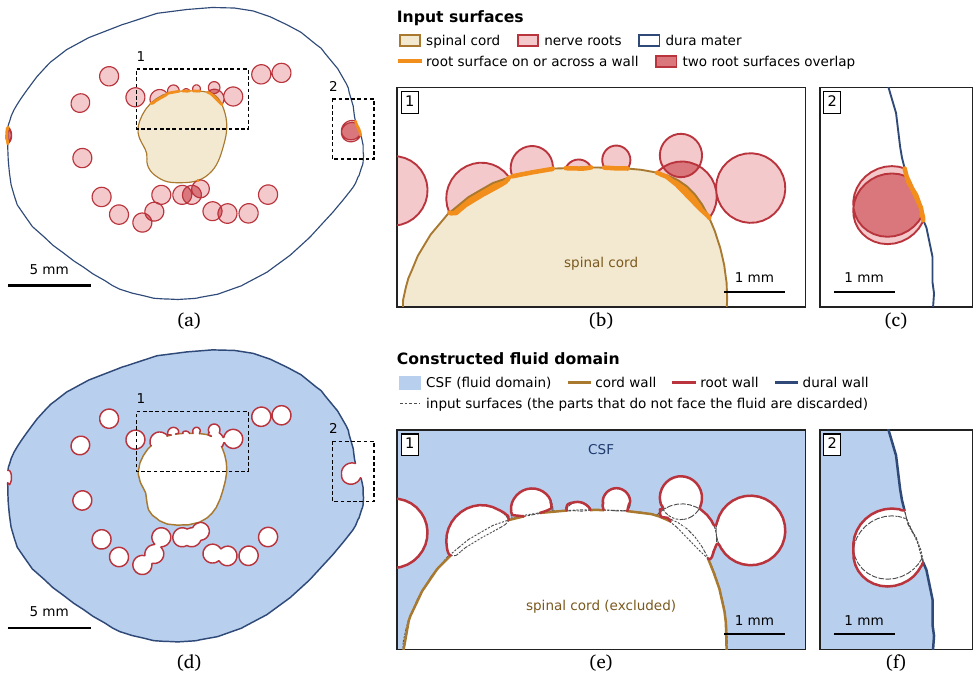}
\caption{(Color online) Input surfaces and constructed fluid domain of the spinal case in the same transverse section. (a) The input surfaces, namely, the spinal cord, the nerve roots, and the dura. The root surfaces that lie on or across a wall are marked in orange. (b) and (c) Close-ups of boxes 1 and 2 in (a), which show nerve roots on the cord surface and on the dura, respectively. (d) The constructed CSF domain in blue, with openings for the cord and the nerve roots. (e) and (f) Close-ups of boxes 1 and 2 in (d), where the dashed lines are the input surfaces. The parts of the input surfaces that do not face the fluid are discarded.}
\label{fig:fsi_nerve_audit}
\end{figure}

Note that the input cord and dura are open tube segments, whereas the Boolean construction requires closed solids. The framework therefore adds construction caps and records them separately from the anatomical surfaces. The framework applies the closed-surface gate to the repaired construction solids and the resulting fluid boundary.
The assembled geometry is also assessed for geometric preservation. The cord, dura, and nerve surfaces have repaired-to-raw surface-area ratios of 1.006335, 1.021525, and 0.902858, respectively. \Cref{fig:fsi_nerve_audit} compares the input surfaces and the constructed fluid domain in the transverse section marked as section plane in \cref{fig:fsi_anatomy}(a). In the input, several nerve roots lie on or cross the surface of the cord and others lie on the dura, while the output keeps only the boundary that faces the fluid.

\begin{figure}[pos=htbp]
\centering
\includegraphics[width=\linewidth]{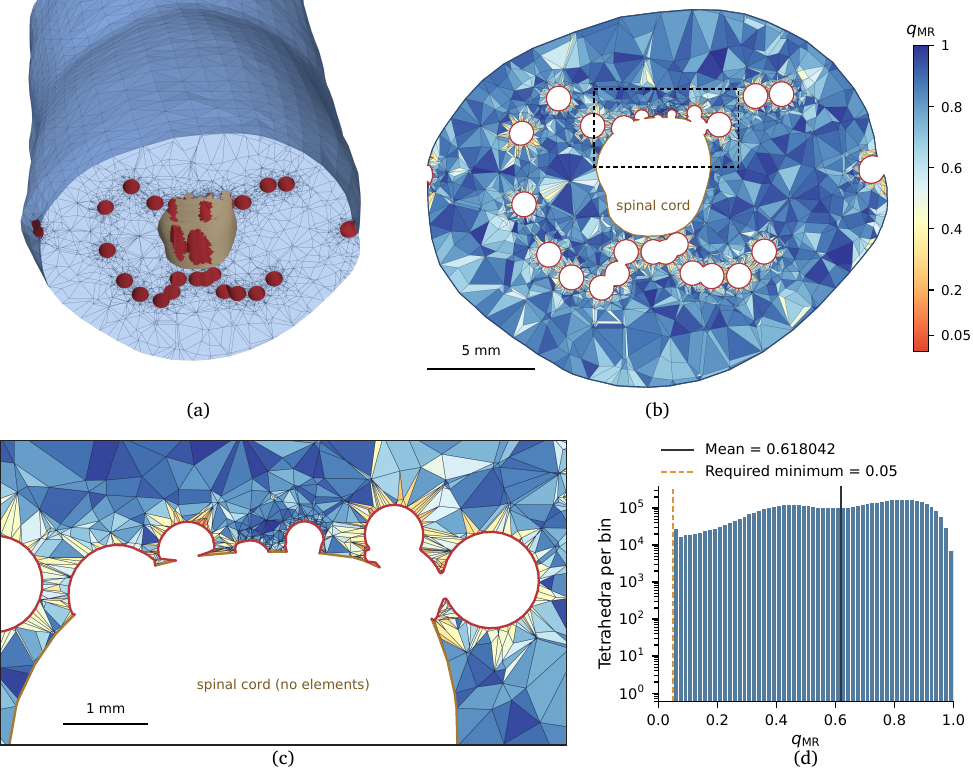}
\caption{(Color online) Tetrahedral mesh of the spinal cerebrospinal-fluid (CSF) domain. (a) Mesh cut by a transverse plane, with the dural wall in blue, the cord wall in beige, and the root walls in red. (b) Transverse section of the mesh colored by $q_{\mathrm{MR}}$. The cord and nerve-root interiors contain no elements. (c) Close-up of the dashed box in (b). (d) Distribution of $q_{\mathrm{MR}}$ over all $5{,}377{,}671$ tetrahedra. The mean is $0.618042$, and every element has $q_{\mathrm{MR}}>0.05$.}
\label{fig:fsi_column}
\end{figure}

The requested output, the CSF domain with the cord and nerve-root interiors excluded, is meshed into $5{,}377{,}671$ tetrahedra and $1{,}395{,}450$ nodes with zero inverted elements. All elements satisfy the requirement $q_{\mathrm{MR}}>0.05$. The mean $q_{\mathrm{MR}}$ is $0.618042$.
The mesh forms one connected fluid region with a volume of $97{,}004.681$~mm$^3$. Checks at every node and tetrahedron centroid detect no violation of tissue exclusion or dura containment beyond $0.0002$~mm relative to the repaired solids.
\mbox{\Cref{fig:fsi_column}} shows the mesh in a transverse cut and the distribution of $q_{\mathrm{MR}}$. The central opening excludes the spinal cord, while the smaller openings exclude the nerve roots.
Note that the red patches visible through the cord opening in \cref{fig:fsi_column}(a) are not nerve roots that penetrate the cord. Only the fluid is meshed, so the cord and the nerve roots are openings in the mesh. Where a nerve root lies directly on the cord, the two openings merge, and the wall of the root opening is visible through the cord opening. The boundary of the mesh is closed, and every red patch lies outside the cord surface.

\begin{table}[pos=htbp]
\centering
\footnotesize
\setlength{\tabcolsep}{4pt}
\renewcommand{\arraystretch}{0.95}

\caption{%
Spinal CSF mesh and geometric validation.
Volume elements belong only to the fluid. The spinal cord and
nerve roots define internal walls. Exclusion and containment
checks use all mesh nodes and tetrahedron centroids relative
to the repaired construction solids.}
\label{tab:spine_conformal}

\begin{tabularx}{\linewidth}{@{}Xr@{}}
\toprule
Audited quantity & Value \\
\midrule

Tetrahedral mesh: $N_t$ / nodes
&

$5{,}377{,}671$ / $1{,}395{,}450$
\\

Face-connected fluid components
&
1
\\

Fluid volume (mm$^3$)
&
$97{,}004.681$
\\

Inverted
tetrahedra
&
0
\\

Duplicate tetrahedra
&
0
\\

Requested output: watertight / boundary edges /
non-manifold edges
&
yes / 0 / 0
\\

CSF closed surface self-intersections (exact)
&
0
\\

Boundary pinched vertices
&
0
\\

Cord / dura / nerve surface-area ratio
(repaired over raw)
&

1.006335 / 1.021525 / 0.902858
\\

Minimum / mean $q_{\mathrm{MR}}$
&
$0.0500000005$ / 0.618042
\\

Elements with $q_{\mathrm{MR}}\leq0.05$
&
$0$
\\

Maximum distance of boundary vertices to the parent-facet plane (mm)
&
$2.016\times10^{-13}$
\\

Nodes or centroids violating tissue exclusion
or dura containment beyond 0.0002~mm
&
0
\\

\bottomrule
\end{tabularx}
\end{table}

\section{Conclusions}
\label{sec:conclusion}

In this work, we develop \agentname, an agentic framework that automates the repair, defeaturing, and meshing of geometric models and keeps every change to the geometry auditable. \agentname combines three distinctive characteristics: (1) no case-specific thresholds, coordinates, or face identifiers are hard-coded in the framework, since every geometry operation is carried out by a script that the framework writes for the current input, (2) no geometry operation is accepted without passing deterministic validation gates, and (3) no run is delivered without a record of what was removed, preserved, and repaired.

Our results demonstrate strong performance across repair, defeaturing, assembly, and meshing tasks.
In the repair tasks, \agentname delivers accepted watertight and edge-manifold surfaces for $35$ of the $41$ models of the VPMR-reference set. Compared with the published VPMR repairs, these outputs are closer to the raw input under the Hausdorff distance in $22$ of the $28$ paired cases, but they are worse under the MSD and the PSNR of rendered views in $23$ and $21$ cases, respectively. The raw-STL set consists of $100$ models that Gmsh cannot mesh without repair. The framework repairs $84$ of them within the required bounds on the Hausdorff distance and the surface-area ratio and meshes them with no inverted elements. For the chick embryo yolk sac, both open surfaces are closed, and their surface areas change by at most $0.5\%$.

In the targeted-defeaturing tasks, the framework removes the letters named in the three requests from the game controller, and the volume and the surface area of the controller change by less than $10^{-3}$ in relative terms. It also removes all the $18$ hardware components of the spine implant and keeps the bone. For the control plate, visual inspection indicates that the output is correct. In the assembly task, the framework builds one connected fluid domain from the spinal cord, the dura, and the nerve roots. The mesh of this domain contains only fluid. None of its nodes or element centroids lies inside the cord or a nerve root, or outside the dura, by more than $0.0002$~mm. None of the six meshes requested in these tasks contains inverted elements, and all their elements satisfy $q_{\mathrm{MR}}>0.05$.

Several limitations remain. First, the framework does not repair every model. It does not reach an accepted output for $6$ of the $41$ models of the VPMR-reference set and for $16$ of the $100$ models of the raw-STL set. Second, the defeaturing is based on the user's request rather than on what a particular simulation needs.

The most promising direction for future research is the integration of the framework with a finite element solver. Having a solver in the loop will permit simulation-based decisions on the required mesh quality or the features that need to be removed.

\section*{Acknowledgements}
This work was partially supported by Eli Lilly and Company, United States.

\appendix
\section{Raw-STL Model Identifiers}
\label[appendix]{app:thingi_identifiers}

\Cref{tab:thingi_inventory} lists the Thingi10K file identifiers of the 100 models of the raw-STL set of \cref{sec:faulty_meshready}, grouped by outcome.

\begin{table}[pos=htbp]
\centering
\footnotesize
\setlength{\tabcolsep}{4pt}
\renewcommand{\arraystretch}{0.92}
\caption{ Thingi10K file identifiers of the 100 models of the raw-STL set, by outcome.}
\label{tab:thingi_inventory}
\begin{tabularx}{\linewidth}{@{}>{\raggedright\arraybackslash}p{0.21\linewidth}>{\raggedright\arraybackslash}X@{}}
\toprule
Outcome & Thingi10K identifiers \\
\midrule
Accepted as \meshready{} (84) & 37111, 38631, 39643, 42194, 43296, 44921, 49382, 49528, 51010, 55561, 58167, 59703, 59706, 60262, 63234, 66108, 66784, 68649, 75655, 76713, 77017, 79194, 80367, 80756, 80761, 80904, 91606, 96658, 96957, 97170, 97187, 97431, 98665, 105862, 106884, 107070, 108336, 110042, 110444, 110995, 118679, 124375, 128344, 129107, 135457, 153960, 165847, 178202, 195697, 196207, 213384, 222747, 248169, 248186, 265204, 296803, 325192, 343534, 346287, 375265, 409624, 462547, 472182, 488047, 669962, 697216, 762592, 763719, 799435, 894830, 956446, 972829, 1018276, 1063851, 1069352, 1083355, 1120777, 1228196, 1273629, 1312963, 1312970, 1411687, 1458689, 1517911 \\
Meshed, not accepted: area gate (1) & 503408 \\
Processed, not accepted (14) & 37009, 41079, 43555, 43978, 81454, 83718, 100335, 270400, 357557, 501154, 502011, 526814, 527583, 1582381 \\
Budget exhausted, no terminal status (1) & 372056 \\
\bottomrule
\end{tabularx}
\end{table}

\section{VPMR-Reference Model Identifiers}
\label[appendix]{app:vpmr_identifiers}

\Cref{tab:vpmr_inventory} lists the 41 models of the VPMR-reference set of \cref{sec:vpmr_comparison}, grouped by the outcomes in \cref{tab:faulty_acceptance}(a).

\begin{table}[pos=htbp]
\centering
\footnotesize
\setlength{\tabcolsep}{4pt}
\renewcommand{\arraystretch}{0.92}
\caption{VPMR identifiers of the 41 models of the VPMR-reference set, by outcome.}
\label{tab:vpmr_inventory}
\begin{tabularx}{\linewidth}{@{}>{\raggedright\arraybackslash}p{0.32\linewidth}>{\raggedright\arraybackslash}X@{}}
\toprule
Outcome & VPMR identifiers \\
\midrule
Accepted (35) & 050, 052, 054, 055, 056, 057, 058, 059, 060, 061, 062, 063, 065, 066, 067, 068, 069, 071, 072, 073, 074, 075, 076, 077, 078, 080, 081, 083, 086, 087, 088, 089, 189, 497, 498 \\
Preservation rejection (1) & 070 \\
Topology-valid warning (1) & 051 \\
Rejected or blocked (4) & 079, 082, 084, 085 \\
\bottomrule
\end{tabularx}
\end{table}

\bibliographystyle{elsarticle-num-names}
\bibliography{references}
\end{document}